%% file: main.tex
\documentclass[journal]{IEEEtran}

\usepackage{censor}
\usepackage{pifont}
\usepackage{comment}
\usepackage{placeins}
\usepackage{graphicx}
\usepackage{xcolor}
\usepackage{adjustbox} 
 \usepackage{url}
  \usepackage{amsmath}
  \usepackage{microtype}
  \usepackage{enumitem}

\StopCensoring

\AtBeginDocument{%
  }

\begin{document}

\title{Interpreting and Specifying Rhythmically Encoded Motion Direction and Speed}

\author{Alessio Bellino,
        Davide Rocchesso,
        and~Chiara Mascetti
\thanks{A preliminary version of this study was presented at Audio Mostly 2025~\cite{bellino2025}; that paper reports part of the results of the same experiment, with the same participants. Section~\ref{sec:prior} details the overlap and what is new in this article.}
\thanks{A. Bellino is with the Department of Computer Science, Pontificia Universidad Católica de Chile, Santiago, Chile (e-mail: abellino@uc.cl). ORCID: 0000-0003-0285-1549.}%
\thanks{D. Rocchesso is with the Department of Computer Science, Università degli Studi di Milano, Milano, Italia (e-mail: davide.rocchesso@unimi.it). ORCID: 0000-0002-0849-7766.}%
\thanks{C. Mascetti is a former student of the Università degli Studi di Milano.}
}


\maketitle

\begin{figure*}[!t]
  \centering
  \includegraphics[width=0.9\textwidth]{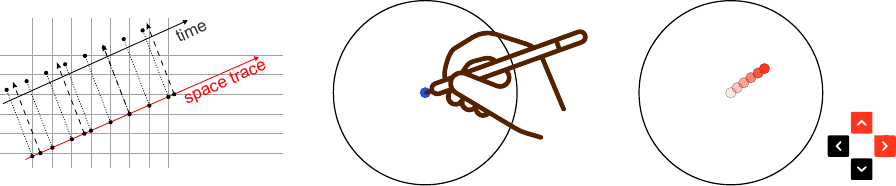}
  \caption{On the left, a physical metaphor: dragging a stick along a grating produces two overlapping rhythms. In the center, Interpret task: participants listen to two overlapping rhythms, for the vertical and the horizontal components of velocity, and move a blue dot towards the circumference at such velocity. On the right, Perform task: participants observe a red dot moving towards the circumference and produce two pairs of taps using the arrow keys, to rhythmically imitate the movement.}
  \label{fig:main}
\end{figure*}

\begin{abstract}
Many objects, whether animate or mechanical, produce rhythms as a result of their movement in space. The rhythmic pattern and tempo are strong indicators of the object speed. In human-machine interaction, it has been shown that it is possible to control the trajectories of objects in two-dimensional space by producing rhythmic sequences. 
A study using two cross-modal mapping tasks aims to investigate how well humans can (i) Interpret concurrent isochronous pulse sequences, cued by panning and spectral brightness, as speed and direction, to be imparted by object dragging, and (ii) Perform, by tapping one axis at a time, rhythmic cells that, once iterated and overlapped, are made to correspond to the speed and direction of a moving visual object. Accuracy and precision measures are provided for interpretation and specification of rhythmically encoded velocity vectors.
\end{abstract}


\section{Introduction}\label{sec:introduction}
Imagine dragging a stick at constant speed along a grating, as illustrated in  Fig. 
\ref{fig:main} (left): The sequence of hits of the stick against the vertical bars is interleaved with the sequence of hits of the stick against the horizontal bars. If the sound pulses produced by hitting the horizontal bars were clearly distinguishable, by timbre or pitch, from those produced by hitting the vertical bars, then the two interleaved sequences could be segregated by ear or, in other words, it would be possible to listen to each of the two components of a velocity vector, each represented by a pulse rate. 

The connection between rhythm and movement is a fundamental aspect of both human and animal locomotion. 
Normally, an object in locomotion, such as a galloping horse, produces a rhythm at a certain pace~\cite{laffi2025rhythm}, and by perceiving the mean rate of such periodic pattern, we may get an impression of speed of the moving object. 

Clues for direction may come from other features of the rhythmic stream, such as the spatial attributes of sounds that reach our ears (i.e., interaural time or level differences, loudness, direct-to-reverberant ratio~\cite{hermes2023perceptual}). In everyday listening, the directional cues of sound impinging on our ears result from direction- and ear-dependent filtering of the ears-head-torso system~\cite{geronazzosonic}. These cues can be reproduced, for headphone listening, with generic or individualized head-related transfer functions. While simple interaural intensity differences or time differences suffice for left-right discrimination, vertical and front-back localization rely on complex spectral filtering~\cite{hebrank1974} —though, as a rule of thumb, sources in front generally sound brighter than those behind us. 
In describing sounds, spatial labels (low or high, along the vertical axis) are consistently used as a function of change of pitch and brightness of auditory stimuli~\cite{pitteri2021}.

In human-computer interfaces, it has been shown how rhythm can be used to monitor and control the speed of a moving object, with absolute position on the plane rendered through pitch and panning~\cite{bellino2024multisensory}, or with direction encoded in the tempo relation between two concurrent rhythmic streams~\cite{rocchesso2024spacetime}. 
Among the reasons that make sequences of pulses at musical tempo\footnote{A commonly-accepted range for musical tempo is between $40$ and $200~\text{beats per minute}$, corresponding to time intervals of $1,500$ and $300~\text{ms}$, respectively. In this study, we consider a slightly larger range of time intervals.}  attractive for information display, is the fact that rhythm perception can be shared between audition and haptics~\cite{bernard2022rhythm}, thus making multisensory data perceptualization possible. 

In data sonification, both pitch and repetition rate of sounds can be equally effective for auditorily graphing time-series data \cite{fovino2024evaluation}, including speed~\cite{walkerMauney2010}. In a systematic review of sonification mappings~\cite{dubusBresin2013}, it was found that the mapping of the physical dimension of velocity to the auditory dimension of tempo was assessed as significantly better when compared to other mappings involving the same physical dimension. A recent review~\cite{prpic2024} examined the role of sound in drivers' speed perception and control, where the engine is considered as the noise source. Even though micro-pulses are ingredients of automotive sounds, their rate in engine and wheel sounds is much higher than tempo or rhythm rates, so that pitch and timbre are the considered auditory dimensions. The fact that pitch  affects the direct perception of speed of a moving object was behaviorally shown through target-collision cross-modal experiments, thus confirming that a natural cross-modal mapping exists, where higher pitches are associated with faster objects~\cite{zhang2021}.

The problem of sonification of points in a multidimensional space can be tackled with psychophysical methods, trying to achieve linearity,
absence of hysteresis and interference in variations along the component axes, with decent resolution~\cite{ziemer2022}. In particular, a psychoacoustic auditory display for navigation on the 2D plane was proposed~\cite{ziemer2018}. In that realization, enriched Shepard tones were proposed for sonification of position along the two orthogonal axes, with pitch being associated to the horizontal axis, and roughness/brightness being associated to the vertical axis. In an auditory target-reaching task, participants produced trajectories that either exploit one-at-a-time segregation or simultaneous integration of the two perceptual dimensions. Such kind of sonification of position on a surface or in a volume is quite abstract, as it has no immediate correlate with everyday experience, and it requires substantial training~\cite{ziemer2023}.

Previous research has shown that motion on a plane can indeed be controlled and monitored just with rhythm, through production and perception of rhythmic cells \cite{rocchesso2024spacetime}. In this kind of interface, elementary sequences of pulses, such as duplets or triplets, are entered by tapping, and their Inter-Onset-Interval (IOI) is set to be inversely proportional to one of the two orthogonal components of the object velocity on the plane. Speed and direction can be monitored by listening to the two overlapping rhythmic streams, corresponding to the two orthogonal components of velocity. The only requirement is that the sounds of the horizontal and vertical pulses are made sufficiently distinct in timbre, pitch, or apparent spatial location, to afford perceptual segregation of the two auditory streams~\cite{hermes2023perceptual}. 

The mental composition of a velocity vector from concurrent rhythms requires some cognitive effort to focus attention on each rhythmic stream, and to combine the speed components along the horizontal and vertical axes, obtained through distinct perceptual tempo-speed mappings. 

From a theoretical and human-computer interaction perspective, we model the spatial navigation based on overlapping rhythmic streams as a {two-stage cognitive process}:

\begin{enumerate}
    \item \textit{Discrete quadrant classification:} The user first identifies the general direction (the spatial quadrant) based on qualitative sensory cues, such as interaural intensity difference (left/right) and spectral brightness (up/down).
    \item \textit{Continuous vector estimation:} Once the quadrant is selected, the user maps the two IOIs onto the continuous variables of the movement, namely the angle and speed magnitude. 
\end{enumerate}
This two-stage process---binary spatial selection followed by continuous spatiotemporal scaling---defines both the opportunities and the cognitive limits of the interface. Polytemporal rhythmic stimuli must be interpreted through both stages to yield a velocity vector. Conversely, the motion of a visually-perceived object can be imitated by performing distinct horizontal and vertical rhythmic cells, demanding the reverse cognitive decomposition.

The rhythm-based velocity control and monitoring has been named TickTacking~\cite{rocchesso2024spacetime}, as it involves sequences of pulses (ticks) and discrete changes of direction (tacks). Humans learn how to chase a moving target by ticking and tacking, coping with constraints, such as the limited range of the tapping rate and the sequentiality of actions along the two axes. The action is temporally sparse, as it occurs at discrete time instants, and the control is inertial, as no action is imparted as long as the controlled object is moving at the intended speed and direction. In a human-machine systems context, human TickTacking behavior has been modeled using a receding-horizon approach, and compared with that of an optimal-control-based agent~\cite{masti2025}.

The direct encoding of the velocity vector as two concurrent polytemporal rhythms produces the cross-modal mapping of visually perceivable spatiotemporal trajectories, into overlapping sequences of pulses that can be experienced and interpreted auditorily (and possibly haptically, with properly displaced actuators). 
Conversely, complex rhythms involving multiple sources can be visualized as pairwise spacetime trajectories, and cast into visual rhythmic glyphs~\cite{erdem2025}.

Limiting to audition as a channel to sense the world, and to finger tapping as a channel to act in the world, there are opportunities and limits of the use of rhythm for the perception and control of trajectories in spacetime. Humans have the auditory ability to segregate concurrent streams~\cite{hermes2023perceptual}, and to detect and reproduce time intervals and their ratios~\cite{nave2024development}.
Relative just noticeable differences in tempo average from over 6\% for single-interval sequences, to less than 3\% for multiple-interval sequences, and are optimal at tempi between $300~\text{ms}$ and $800~\text{ms}$~\cite{friberg1995,drakeBotte1993,miller2005}.  

While the principle of using auditory tempo to represent speed is established in sonification~\cite{walkerMauney2010}, its perceptual precision remains largely unquantified. Such measurements would require a perception-action task, of the kind that has been successfully used to show a natural mapping between pitch and speed~\cite{zhang2021}, but has not yet been applied to the tempo-velocity relationship. Furthermore, it is unknown how the precision of this tempo-based mapping is affected by the cognitive load inherent in more ecologically valid scenarios, such as 2D navigation, which require the simultaneous segregation and mental integration of concurrent rhythmic streams. This study addresses part of this gap by providing measures of accuracy and precision of the rhythmic velocity vector in two dimensions, for one specific laboratory interface configuration.

While it has been shown that the production of rhythmic cells by tapping is suitable for controlling trajectories in space~\cite{rocchesso2024spacetime}, the role of auditory feedback in filling the gaps left by visual feedback has not been fully elucidated. In fact, within those gaps, trajectories could be imagined by continuation as well as deduced from rhythm. In the proposed cross-modal study, we address the specific question of how accurate and precise the rhythm-mediated perception and production of speed and direction are. We aim at demonstrating that humans can interpret two overlapping sequences of pulses (or rhythms, for simplicity) and reproduce, with some uncertainty, the direction and speed of a moving object, when each sequence of pulses corresponds to one component of the velocity vector. The study also seeks to show that participants can specify two overlapping rhythms by sequentially tapping one rhythmic cell per axis, as in TickTacking~\cite{rocchesso2024spacetime}, the two cells being then iterated by the system to produce a linear motion trajectory, and to measure the accuracy and precision of perception and action of rhythmic trajectories through cross-modal mapping tasks.
The rhythmic cells here considered are duplets that, when iterated, compose two isochronous sequences of pulses overlapping in time, one corresponding to the horizontal and the other to the vertical components of velocity.

\subsection{Relation to Prior Work}\label{sec:prior}
TickTacking~\cite{rocchesso2024spacetime} introduced rhythm-based velocity control and evaluated it in separate target-following studies without measuring velocity-control accuracy. A preliminary open-access conference paper~\cite{bellino2025} introduced the {Interpret} and {Perform} tasks for the same 20-participant experiment, whose baseline results are reproduced and expanded here, with the addition of: (1) a two-stage cognitive framing with a statistical model of directional flips; (2) stimulus speed and angle distributions; (3) reaction-time analyses and error/reaction-time dependencies on stimulus speed and direction; and (4) the effect of task order, workload ratings, and qualitative participant comments.


\subsection{Research Objectives}
\begin{itemize}
    \item[RO1] Showing that humans can {interpret} two concurrent isochronous pulse sequences and reproduce the direction and speed of a moving object, when each of the two sequences is made to correspond to one of the components of the velocity vector;
    \item[RO2] Showing that humans can {specify} rhythmic cells from motion, i.e., sequentially tap one duplet per axis, such that the two concurrent rhythms resulting from this sequential specification correspond to a visually perceived linear motion trajectory;
    \item[RO3] Measuring the accuracy and precision of perception and action of rhythmic trajectories, by two tasks of cross-modal mapping between perception and action.
\end{itemize}

\section{Method}
The study is based on two tasks, respectively addressing research objectives RO1 and RO2: The first task requires participants to Interpret two concurrent pulse sequences as motion, to be reproduced by manual action; The second task requires participants to Perform and specify rhythmic cells by tapping, in response to visual motion.
A demonstration video of the Interpret and Perform tasks is available and was used to instruct the participants\footnote{\url{https://youtu.be/2NrITqbthks}}.
The experimental design and procedures were reviewed and approved by the Ethics Committee of the University of Milan.

\subsection{Participants}

Participants were recruited through advertisements on the research lab's social media channels and internal communications within the Department of Computer Science at the \censor{University of Milan}. Participants were required to be between 18 and 50 years old to minimize confounding variables associated with age-related declines in hearing acuity—specifically high-frequency sensitivity—and sensorimotor agility. While no specific experience was necessary, participants were asked to report their level of musical practice. Participation was entirely voluntary, with no compensation provided. Each participant attended a single session lasting approximately 30 minutes.

Overall, the study involved 20 participants (16 males, 4 females) with an average age of 22.9 years (SD = 2.3). Fourteen participants reported having musical experience, with an average of 10 years (SD = 5.0).

\subsection{Apparatus}
The experiment was conducted in a soundproof and quiet room. Each participant was seated in front of a tablet-display  (Wacom One 13.3", $1920 \times 1080$, tilted position) and wore circumaural headphones (Beyerdynamic DT 770 Pro). 

For Task 1, interaction was facilitated using a stylus on the tablet-display. For Task 2, a programmable mechanical mini-keyboard was used, with the directional arrows assigned to four keys arranged as~{\large \ding{69}}. Both input devices were connected to a computer (Apple iMac). The main display of the computer was visible to and controlled by the experimenter.

The  experiment was run on a Chrome browser in full screen, showing a circle having a diameter of {$400$ pixels, corresponding to $6.13$ cm at the chosen resolution. The machine- and human-controlled objects were respectively displayed as red and blue dots having a diameter of {$20$} pixels.}

The experimenter was responsible for configuring all devices and preparing the required software in the web browser.

\subsection{Stimuli}

The auditory stimuli were made of repetitions of four sound samples, each indicating one of the four directions:
\begin{enumerate}
\item[left-] an isolated click of the recording of the electro-mechanical directional sound of a car\footnote{\url{https://freesound.org/people/dersuperanton/sounds/434819/}}, presented monaurally to the left ear. Linear-frequency spectral centroid: $3.8~\text{kHz}$. 
\item[right-] the same as (left), presented monaurally to the right ear;
\item[down-] the same as (left), transposed to have linear-frequency spectral centroid at $1.5~\text{kHz}$, and diotically presented to both ears;
\item[up-] the same as (left), transposed to have linear-frequency spectral centroid at $10.0~\text{kHz}$, and diotically presented to both ears.
\end{enumerate}
The rationale for the design of stimuli was driven by the need of having a natural and effective way to distinguish between opposite semi-axes (discrete quadrant classification), as well as to afford segregability of concurrent streams (for continuous vector estimation). In particular, the up/down discrimination is based on spectral brightness which is both perceptually~\cite{hebrank1974} and symbolically~\cite{pitteri2021} related to verticality. Panning and spectral centroid were fixed per semi-axis and did not vary with speed or angle: they support stream segregation and cue the axis and the sign of each velocity component (the quadrant), but carry no information on the magnitude of either component. Within a quadrant, only the two IOIs varied across trials.

Values for speed and angle were derived from values of IOI for the vertical and horizontal components, randomly generated with a uniform distribution in the range {200~\text{ms} -- 1600~\text{ms}}.
Consequently, each of the horizontal and vertical components of motion always produced a corresponding sequence of pulses that range between slow tempo and fast tempo, and are perceived as polytemporal rhythms. As the IOI could not approach zero nor infinity, any motion along the main axes was automatically excluded from the range of possibilities.
The choice of distributing the IOIs uniformly within a range is justified by the tasks, where participants are perceiving (Interpret) and producing (Perform) time intervals, and perception-production of intervals is nearly linear~\cite{grondin2015}. However, the uniform distribution of horizontal and vertical IOIs produces distributions of speed and angle that are far from being uniform.
Specifically, the generated speeds yield a theoretical median of 72.44 pixels/s, while the angle distribution heavily peaks at the 45\textdegree{} diagonals. The derivation of the probability density functions for both speed and angle, alongside their respective histograms, is available in the Supplementary Materials.

\subsection{Procedure}

Participants were asked to read and sign an informed consent form. The experimenter ensured that participants understood the consent form and answered any questions they had. Subsequently, participants provided personal data through a paper questionnaire, and the experimenter noted any additional comments made by the participants.

\subsubsection{Training}
Participants were instructed on how to produce rhythmic patterns to control the horizontal and vertical components of the velocity of a dot on the screen. They were required to produce forty trajectories by tapping on the four directional keys. The horizontal component was set by tapping twice on the left or right keys, while the vertical component was set by tapping twice on the up or down key. 
During this process, participants listened to a few repetitions of the duplet they produced for each component (horizontal and vertical) and observed the resulting movement of the dot. The training was designed to help them learn that faster rhythms (shorter IOIs) for a given motion component would result in faster movement along the corresponding axis, and that the combination of the two rhythmic speeds would define the overall speed and direction of the moving dot. 
The underlying assumption is that the direct production of rhythms by tapping would enhance the embodied cognition of the association between rhythms and speed/direction.
The training phase lasted approximately ten minutes.

\subsubsection{Interpret Task}
Participants listened to two overlapping rhythms and moved a dot from the center to the circumference of a circle using a pen (see Fig. \ref{fig:main}, center), based on the perceived direction and speed. After each response, the target dot was shown moving along the target trajectory while the stimulus continued for about $3.5$~s, thus providing knowledge of results. Forty trials with random directions and speeds (different for each participant) were conducted. This test phase lasted approximately ten minutes.

\subsubsection{Perform Task}
Participants observed a dot moving from the center to the circumference of a circle and produced two rhythmic cells (two duplets) corresponding to the horizontal and vertical components of this movement using directional cursor buttons (see Fig. \ref{fig:main}, right). The horizontal and vertical duplets were tapped one after the other, in an order freely chosen by the participant. After each response, the participant's dot was shown moving at the specified velocity together with a replay of the target dot, while the two pulse sequences corresponding to the target velocity were played; the participant's own duplets were not sonified. Forty trials with random directions and speeds (different for each participant) were conducted. This test phase lasted approximately ten minutes.

\subsubsection{Subjective evaluation}
After having performed both tasks, each participant was asked to fill two Raw-NASA-TLX questionnaires~\cite{hart2006}, one for the Interpret and one for the Perform task. The Raw-NASA-TLX questionnaire is aimed at giving a six-fold assessment of perceived workload, along the scales of mental demand, physical demand, temporal demand, performance, effort, and frustration. The paper-and-pencil version with 21 gradations of the rating scales was used, with $-10$ corresponding to “very low” demand and $+10$ corresponding to “very high” demand. Moreover, the participants were asked to leave written comments about the learning process, any tactics they may have followed, any sensation of engagement, or any other thoughts they may want to report.

\subsection{Data Collection}

For each test, we recorded both the target angle and speed, which were randomly generated by the software, as well as the angle and speed produced by the participant. 
In addition to these performance metrics, all relevant timestamps were recorded to calculate reaction times: the start of the stimulus (auditory or visual), the initiation of the user stylus movement (Interpret task), and every key press (Perform task).

Our goal is to assess the accuracy and precision in reproducing the target speed and direction under two different stimulus conditions: auditory rhythm and visual motion. Specifically, we compare two conditions: Interpret, where participants respond to auditory rhythmic stimulation by dragging a target, and Perform, where participants respond to visual movement stimulation by tapping directional buttons.

The reaction time for the Interpret task was calculated as the time elapsed from the start of the auditory stimulus to the moment the user began moving the dot with the stylus. For the Perform task, the calculation is more nuanced as the response involves producing two separate rhythmic duplets. Although the velocity and direction of the dot are perceptible as soon as it begins to move, the user must translate this single motion vector into two distinct rhythmic patterns for the horizontal and vertical components. Therefore, we define the Perform reaction time as the duration from the moment the visual dot starts moving until the first tap of the second duplet. 
This endpoint serves as a robust marker that the participant has completed the entire cognitive process: perceiving the motion, mentally decomposing it, formulating both corresponding IOI, and initiating the full two-part response.

\subsection{Data Analysis}
Given that some users' data deviate significantly from normality, as indicated by the Shapiro-Wilk test (p $<$ 0.05), we use non-parametric statistics. As a measure of accuracy, we use the median. As a measure of precision,  we use the interquartile range (IQR).

Each participant completed 40 trials in each of the two tasks, and descriptive statistics were collected per participant.

Across the $800$ Perform trials, participants tapped the two duplets sequentially as instructed, with overlapping duplets occurring in only $0.25\%$ of trials, and showed no strong axis-order preference (horizontal first in $47\%$ of trials).

As outlined in Section~\ref{sec:introduction}, we evaluate user performance according to the two-stage cognitive model: (1) discrete quadrant classification, and (2) continuous vector estimation. 

To evaluate stage-1 confusability, we analyzed the categorical directional errors, or flips. Among the $20 \times 40 = 800$ trials, in the Interpret task we recorded $4$ horizontal flips (left-right confusion), $32$ vertical flips (up-down confusion), and $2$ double flips. In the Perform task, we recorded as few as $2$ horizontal flips and $8$ vertical flips.
Due to the sparsity of horizontal errors, we performed a Bayesian logistic mixed-effects model on all trials, treating directional flips as binary outcomes. The model included axis (horizontal vs. vertical) and task (Interpret vs. Perform) as fixed effects, with a random intercept for participant.

The analysis reveals that the log-odds of a flip were credibly higher for the vertical axis than for the horizontal baseline ($\text{Posterior Mean} = 1.49, \text{Post. SD} = 0.16$). In the Interpret task the vertical axis was cued by spectral brightness and the horizontal axis by panning, so in this design the effect of the axis cannot be separated from that of the cue type; vertical flips also prevailed in the Perform task ($8$ vs.\ $2$), whose stimulus was visual, although these counts are small. Furthermore, when comparing across tasks, the log-odds of a flip were credibly lower in the Perform condition compared to the Interpret baseline ($\text{Posterior Mean} = -1.45, \text{Post. SD} = 0.31$). This may reflect a higher demand when decoding the semi-axis cues of two concurrent auditory streams, as compared to the visual-to-motor conversion of the Perform task, although task is confounded here with stimulus modality and response device.

For evaluating stage 2, we strictly analyzed trials where the initial quadrant was correctly classified. In fact, calculating continuous distance or angular errors on a flipped response (e.g., averaging an intended $+45^\circ$ vector with a mistaken $-135^\circ$ response) is mathematically unsound and would misrepresent precision. Thus, all flipped trials were excluded from the subsequent continuous metrics analysis, and the resulting accuracy and precision values are conditional on correct quadrant classification ($762$ of $800$ Interpret and $790$ of $800$ Perform trials).

Accuracy (bias) in both speed and angle for stage 2 was measured by computing the median error ($\text{Q2}_\text{users}$) for each participant across their correctly classified trials, capturing signed errors computed as stimulus minus response: a negative speed error thus indicates a response faster than the stimulus. In the regression analyses and in the comparison between task orders, the sign of the angle error was inverted in the second and fourth quadrants, so that a positive value indicates a deviation toward the horizontal axis.
The overall accuracy was then determined as the median of the participants' median errors: $\text{median}(\text{Q2}_{\text{users}})\, .$
A median significantly different from zero indicates a bias in angle or speed.

Precision (dispersion) was quantified using the interquartile range (IQR). For each participant, we calculated the IQR of their errors using the first quartile ($\text{Q1}_\text{users}$) and the third quartile ($\text{Q3}_\text{users}$). To obtain an overall measure of precision, we computed the median first and third quartiles across all participants: $\text{median}(\text{Q3}_{\text{users}}) - \text{median}(\text{Q1}_{\text{users}}) \, .$

The measures of accuracy and precision can indeed depend on stimulus velocity and angle, and such dependencies can be highlighted through scatterplot and regression. Linear mixed models, accounting for variability across participants, help highlight where dependencies are significant. In particular, by symmetry considerations, dependency on angle can be reduced, in each quadrant, to deviations from the diagonal. In other words, zero deviation corresponds to motion along the diagonal (with identical horizontal and vertical IOIs), and maximum deviation corresponds to the maximal proximity to the main axes that can be achieved due to the IOI limits ($38$ degrees). These deviations were taken in absolute value, irrespective of the axis toward which the direction leans.

Since the order of the two tasks alternated between participants, comparing the Interpret-first and the Perform-first participants shows whether task order affects accuracy.

Reaction times were summarized in the same way, by the median and the IQR of each participant and by the median of these values across participants.

The Raw-NASA-TLX scores are compared between tasks, scale by scale, with non-parametric tests, without extracting a summary workload index~\cite{babaei2025}; the written comments are analyzed qualitatively.

\section{Results}\label{sec:results}
For speed and angle, we report measures of accuracy and precision, thus addressing research objective RO3, and then how these measures vary with the speed and angle of the stimulus.

\subsection{Speed accuracy and precision}
\label{speed_accuracy_precision}
\begin{figure}[t]
  \centering
  \adjustbox{scale=0.93,center}{
    \includegraphics[width=\columnwidth]{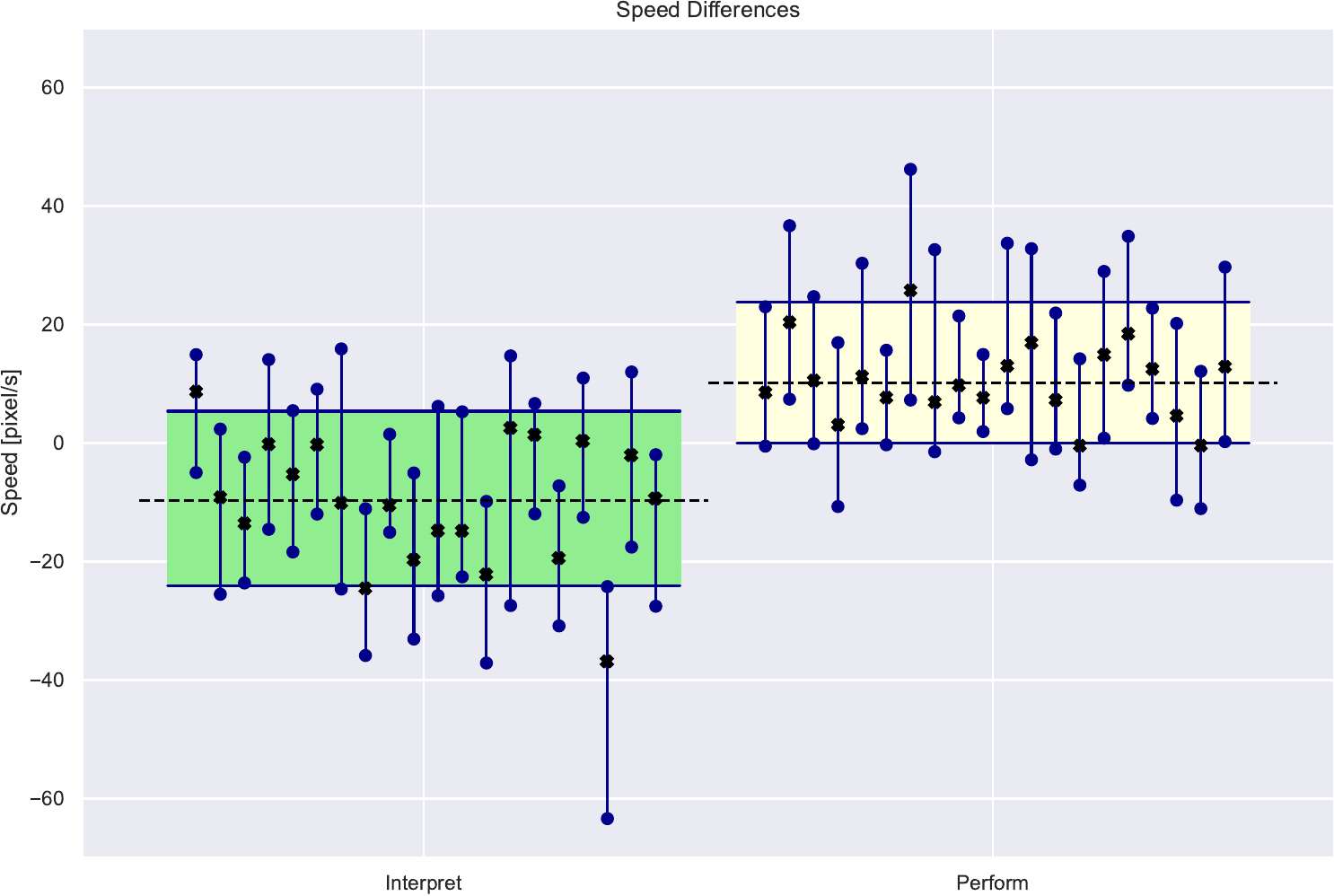}%
  }
  \caption{The boxplot displays the speed-error data for both the {Interpret} and {Perform} conditions, highlighting accuracy (deviation from zero of the dashed horizontal lines) and precision (height of the boxes). The vertically-aligned dots and star represent the quartiles and median for a single user, while the blue vertical line indicates the corresponding IQR.}
  \label{fig:speeddiffuser}
\end{figure}

We can definitively reject the null hypothesis that the median speed is zero for both {Interpret} and {Perform} studies (see Fig. \ref{fig:speeddiffuser}), confirming the significance of the speed bias. The median speed for the {Interpret} condition is \(-9.7 \, \text{pixels/s}\) and is significantly different from zero (Wilcoxon signed-rank test, $p < 0.01$), whereas for the Perform test it is \(10.1 \, \text{pixels/s}\) and is also significantly different from zero (Wilcoxon signed-rank test, $p < 0.01$), providing a robust measure of accuracy. The median of Q1 values and the median of Q3 values across all participants are represented as lower and upper boundaries of the boxes in Fig.~\ref{fig:speeddiffuser}, and their difference gives a measure of precision.

For the {Interpret} condition, the median of Q1 is \(-24.1\), while for Q3 it is \(5.3\), resulting in an overall precision of \(29.4 \, \text{pixels/s}\). In the Perform condition, the median of Q1 is 0.0, and for Q3 it is 23.8, yielding an overall precision of \(23.8 \, \text{pixels/s} \).
These precision measures can be understood as differential speed thresholds in the perception-action tasks for the Interpret and {Perform} conditions.

From the boxplots, it can be observed that the significant difference between the Interpret and Perform conditions is symmetric in terms of speed deviations from the ideal. In the Interpret condition, the median speed deviation was \(-9.7 \,\text{pixels/s} \), indicating that participants produced a movement faster than the speed specified by the rhythmic auditory cue. In the Perform condition, the median speed deviation was \(+10.1 \, \text{pixels/s}\), indicating that participants produced a slower rhythm, as compared to the speed of the visual stimulus.

\subsection{Angle accuracy and precision}
\label{angleAccuracyPrecision}
We fail to reject the null hypothesis that the median angle is zero for both the Interpret and Perform conditions. The median angular errors were close to zero, with the Interpret condition showing a median of \(-0.10\) and the {Perform} condition a median of \(0.06\). The Wilcoxon signed-rank test revealed no significant difference between the medians of the two conditions and zero ($p > 0.05$), indicating no systematic bias in the angular errors for either condition.

\begin{figure}[t]
  \centering
  \adjustbox{scale=0.93,center}{
    \includegraphics[width=\columnwidth]{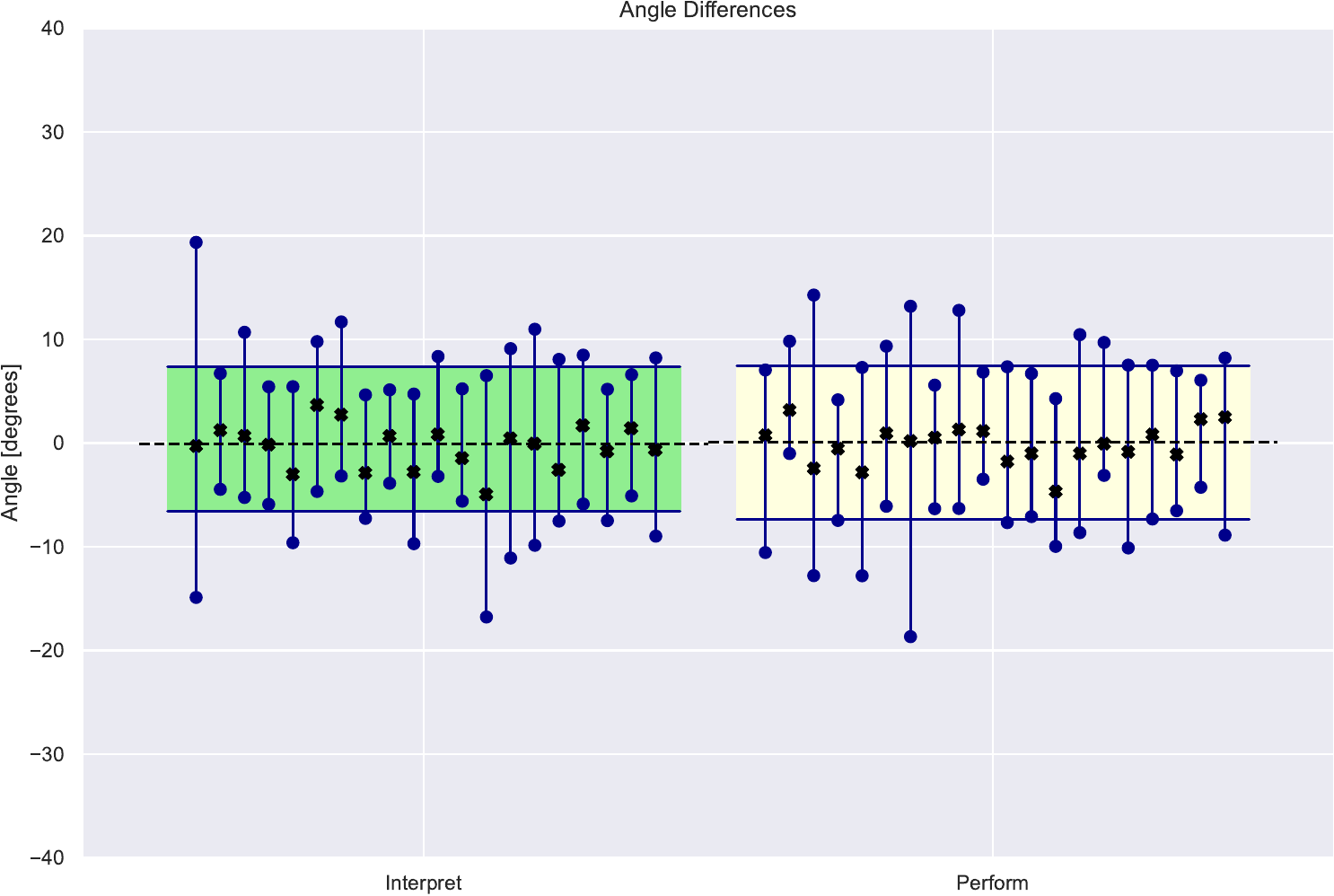}
  }
  \caption{
  {The boxplot displays the angle-error data for both the {Interpret} and {Perform} conditions, highlighting accuracy (deviation from zero of the dashed lines) and precision (width of the boxes). The vertically-aligned dots and star represent the quartiles and median for a single user}, while the blue line indicates the corresponding IQR.}
  \label{fig:anglesiqr}
\end{figure}

The first (Q1) and third (Q3) quartiles for all users are represented in a comprehensive boxplot in Fig. \ref{fig:anglesiqr}, where each user's IQR is highlighted with a blue vertical line linking Q1 and Q3, both for {Interpret} and {Perform} conditions. This visualization allows us to display the variability of IQR (or precision) across users. To quantify the general variability, we calculate the median of Q1 values and the median of Q3 values across all participants. These medians correspond to the {lower and upper} boundaries of the boxes in the boxplot, and the difference between the two medians gives us an overall measure of angular precision.

For the {Interpret} condition, the median of Q1 is \(-6.5\), while for Q3 it is \(7.3\), resulting in a precision of \(13.9 \, \text{degrees}\). In the Perform condition, the median of Q1 is \(-7.3\), and for Q3 it is \(7.4\), yielding a precision of \(14.8 \, \text{degrees}\). 
Such measures of precision can be interpreted as differential thresholds of angle in the perception-action tasks of the Interpret and Perform conditions.
To assess potential differences in angle between the Interpret and Perform conditions, a Wilcoxon signed-rank test was performed on the medians of Q1, revealing no significant difference ($p = 0.81$). A similar non-significant result was obtained for Q3 ($p = 0.28$).

\subsection{Reaction time}
\begin{figure}[t]
  \centering
  \adjustbox{scale=0.93,center}{
    \includegraphics[width=\columnwidth]{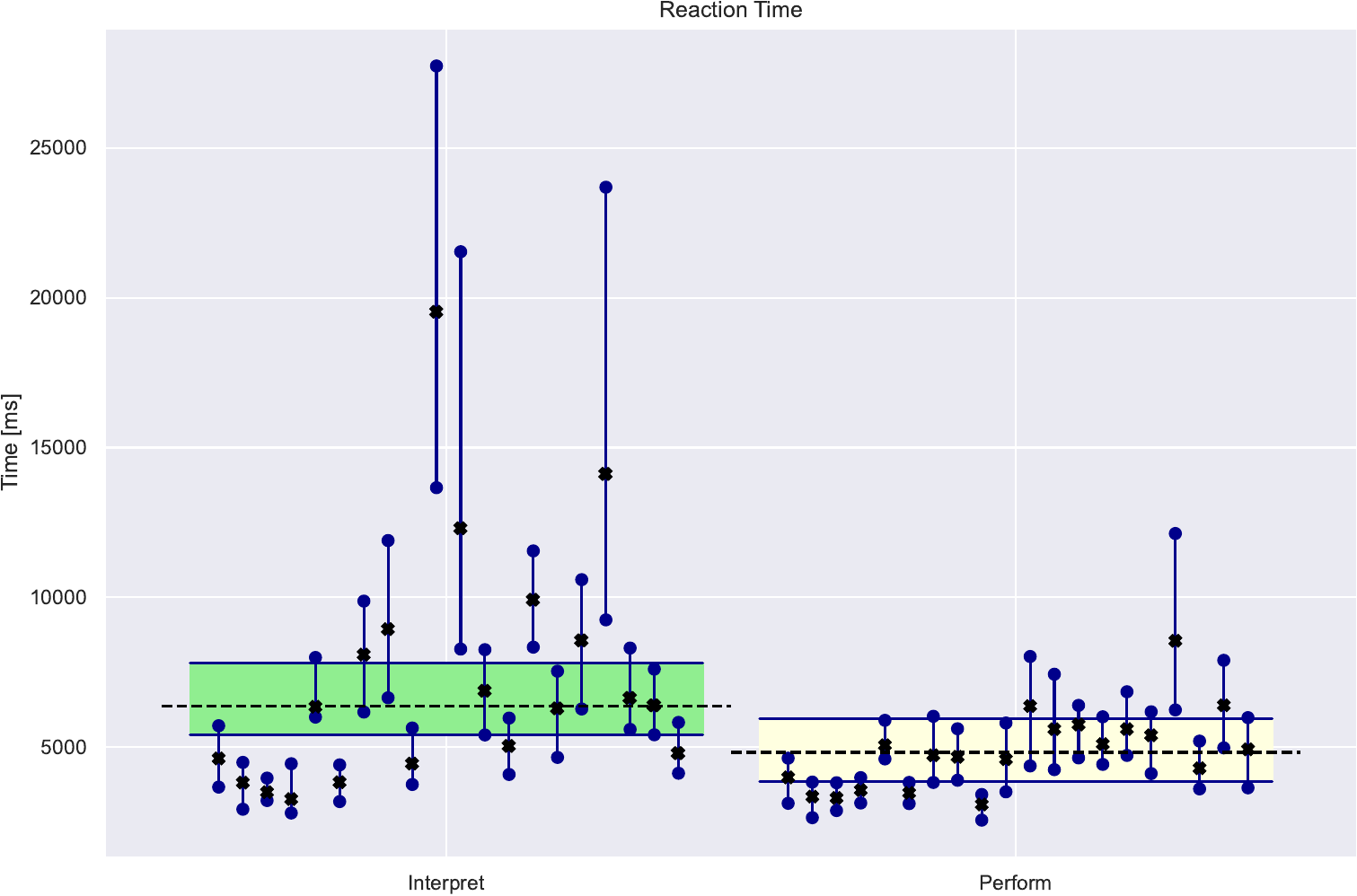}
  }
  \caption{Distribution of reaction times for the {Interpret} and {Perform} conditions. The plot highlights the median response time for each condition (dashed horizontal lines) and the interquartile range (height of the colored boxes), which reflects the consistency of the reaction times across trials. The vertically-aligned dots and star represent the quartiles and median for a single user, while the blue vertical line indicates the corresponding IQR.}
  \label{fig:reactionTime}
\end{figure}
Reaction times, whose distribution is shown in Fig.~\ref{fig:reactionTime}, were shorter in the Perform task (median = $4832~\text{ms}$) than in the Interpret task (median = $6377~\text{ms}$; Wilcoxon signed-rank test, $p < 0.001$), and more consistent (IQR = $2080~\text{ms}$ vs.\ $2387~\text{ms}$).

\subsection{Dependency of Errors on Stimulus Parameters} 
Since the perception of speed and direction is derived from the IOIs, and just noticeable differences in time intervals depend on the duration of the interval~\cite{miller2005}, we examined whether the errors depend on target speed and angle. The linear mixed models are detailed in the Supplementary Materials; below, we summarize the main trends.

\subsubsection{Speed Accuracy is Speed-Dependent}
In both tasks, the magnitude and sign of the speed error are influenced by the speed of the stimulus. In the {Interpret} task, participants exhibited a general tendency to overestimate speed (moving the stylus faster than the auditory rhythm dictated). This tendency to move faster than the auditory rhythm was present across the entire speed range, although the error magnitude marginally decreased at highest tempos.

Conversely, the {Perform} task revealed a stronger speed dependency. While participants slightly overestimated very slow visual movements, they significantly underestimated faster ones. As the visual dot moved faster, the motor constraints and cognitive load of tapping short IOIs became apparent, leading participants to produce rhythms that were systematically slower than the target. This undershooting worsened proportionally as the target speed increased.

Additionally, the accuracy of reproducing speed showed a significant dependency on target direction. In the {Interpret} task, the tendency to overestimate speed was highest when listening to perfectly diagonal rhythms (identical IOIs) and marginally attenuated as the trajectory approached the main axes. Conversely, this directional dependency operated in the opposite direction and was particularly pronounced in the {Perform} task. When observing diagonal visual trajectories, participants tapped the speed almost flawlessly. However, as the visual trajectory deviated from the $45^\circ$ diagonal toward the main axes, participants increasingly underestimated the speed. This suggests that physically executing two highly asymmetric IOI ratios (required for off-diagonal movements) imposes a higher motor and cognitive load than managing two identical IOIs (on the diagonal), leading users to systematically slow down their tapping response.

\subsubsection{Directional Accuracy is  Robust}
Unlike speed, the accuracy of the directional angle proved to be more stable. In both the {Interpret} and {Perform} tasks, the angle error depended little on the speed of the stimulus (in the Interpret task, the slope was small but significant; see the Supplementary Materials). Whether the target was moving slowly or rapidly, participants maintained a consistent precision in reproducing the correct direction.

Furthermore, angular precision was generally stable regardless of the target angle itself. We observed only a marginal systematic bias in the {Interpret} task, where participants interpreting diagonal rhythms tended to shift their stylus trajectories slightly (about $2^\circ$) toward the horizontal axis. In the {Perform} task, angle errors were evenly distributed around zero with no significant deviation effect. 

Overall, these findings suggest a decoupling in cognitive difficulty: while absolute speed perception and reproduction (based on absolute IOI values) degrade under cognitive or motor load at higher tempos, the judgment of direction, a quantity determined by the ratio between the two IOIs, retains its robustness.

\FloatBarrier

\subsection{The Role of Reaction Time}
Further analyses, detailed in the Supplementary Materials, show that reaction times decreased with stimulus speed (Interpret: $-25.70~\text{ms/(pixels/s)}$; Perform: $-11.46~\text{ms/(pixels/s)}$; both $p < 0.001$) and for directions closer to the main axes (Interpret: $-79.00~\text{ms/degree}$ of deviation from the diagonal, $p < 0.001$; Perform: $-21.58~\text{ms/degree}$, $p = 0.003$). Reaction time was related to accuracy only for speed error in the Interpret task, where longer reaction times were associated with a slightly stronger tendency to overestimate speed ($p = 0.026$).

\subsection{Task order}
The angle and speed errors were compared between the Interpret-first and the Perform-first participants. Since the two groups consist of different participants ($10$ Interpret-first and $10$ Perform-first), each participant was summarized by the median of their errors on correctly classified trials, and the groups were compared with the Mann--Whitney U test (Table~\ref{tab:transferLearning}). 
No significant difference was found (all $p \ge 0.12$).
\begin{table}[hb]   
    \centering
    \begin{tabular}{||c|c|c||} \hline
                    & Interpret & Perform\\ \hline \hline
       angle error [degrees] & (0.47, 1.62) n.s.  & (-0.91, 0.74) n.s.\\
       speed error [pixels/s] &  (-7.68, -12.08) n.s. & (10.91, 7.67) n.s.\\ \hline 
    \end{tabular}
    \caption{Angle and speed errors, in the Interpret and Perform tasks. The numbers in brackets represent the median errors for Interpret-first and for Perform-first groups, respectively. Medians of participant medians, on correctly classified trials. Significance of the Mann--Whitney U test is reported.}
  \label{tab:transferLearning}
\end{table}

\subsection{NASA-TLX Questionnaires}
Subjective workload was assessed using the Raw-NASA-TLX questionnaire. Overall, participants found both tasks to be quite mentally demanding, yet physically undemanding, with low levels of frustration. A Wilcoxon signed-rank test revealed no significant differences in perceived workload between the Interpret and Perform conditions across any of the six scales. Detailed questionnaire scores and statistical analyses are provided in the Supplementary Materials.

\subsection{Qualitative Analysis}
From the written comments left by participants at the end of the session, we can extract some recurring themes concerning the learning process, the adopted strategies, and the perceived difficulties. Participants are identified by numbers (P1 to P20). 
\subsubsection{Interpret Task} 
Sixteen out of the 20 participants provided feedback on the Interpret task. 
A primary theme was the cognitive challenge of simultaneously processing two information streams (speed and direction). Participants reported that focusing on one aspect often led to errors in the other (P1, P2, P5). One user noted that trying to get the direction right often resulted in producing a slower speed than intended (P2).
Despite this initial difficulty, many reported a clear learning effect and progressive improvement (P4, P6), feeling that the first few trials served as a useful calibration period (P3) and that the task became more ``automatic'' with practice (P9). 
To manage the task complexity, participants developed various strategies. A common approach was to mentally deconstruct the motion into its Cartesian components, analyzing one and then the other (P20). 
Others tried to identify mathematical ratios between the rhythms to determine the angle (P10, P19), while resorting to a more intuitive ``by feeling'' approach for the overall speed (P19). This aligns with another frequently reported opinion: that reproducing the correct speed was more difficult than the direction (P7, P19), with one participant noting that focusing on ratios for direction hindered their speed evaluation (P10). 

\subsubsection{Perform Task} 
Eighteen participants commented on the Perform task. 
The difficulty of accurately reproducing the target speed was a predominant theme, which many found to be the most complex part of the task (P2, P3). 
The cognitive load of managing speed and direction simultaneously was also a recurring point of difficulty, with participants feeling that focusing on one aspect would cause them to get distracted and make mistakes on the other (P2, P12, P20). 
The strategies to overcome these challenges included establishing a rhythm by counting or practicing tapping before committing to the input (P4, P6, P10), or deconstructing the task by focusing on one component first and then setting the second in proportion to it (P3, P11). Similar to the Interpret task, many participants reported a learning effect, stating that their performance improved and the action became more automatic as the trials progressed (P1, P9, P12). 
When comparing the two tasks, some found the Perform task to be more difficult (P13). To improve performance, one user suggested that the training phase should include exercises to better understand the maximum and minimum speeds by isolating the horizontal and vertical components (P8).

\section{Discussion}

Following a brief training, participants learned to associate rhythm with speed for two cross-modal mapping tasks: interpreting rhythms into motion (RO1) and specifying rhythms from motion (RO2).

The small number of quadrant mistakes indicates that the proposed cross-modal mappings are effective, at least to preserve the quadrant information from perception to action. A relatively larger number ($32$ in total) of flips was recorded along the up-down axis in the Interpret case. This may indicate a residual confusability between the up and down sounds of the vertical rhythmic component, despite their distant spectral centroid that makes the up sound much brighter than the down sound.   
We hypothesize this is due to the nature of the sensory mapping: the horizontal axis used direct spatial audio (maximal interaural intensity difference), whereas the vertical axis relied on spectral brightness, whose relation with directional audio in the median plane is less direct~\cite{hebrank1974}. It is true that the vertical dimension can rely on symbolic associations~\cite{pitteri2021}, but these are likely more prone to confusion under cognitive load.

The achieved precision in cross-modal speed conversion is slightly smaller in the Perform task ($23.8 \, \text{pixels/s}$) than in the Interpret task ($29.4 \, \text{pixels/s}$), in both cases with a value comparable to the slowest end of the speed range.  
Moreover, the speed error is indeed increasing with speed itself, more for Perform than for Interpret, possibly because of the uncertainty in tapping short IOIs.

The results reveal a systematic bias in speed when transitioning across modalities, despite prior learning.
The symmetry in deviations suggests that the transformation of information between rhythm and movement is not perfectly balanced. When converting rhythm into motion (Interpret), participants tended to move faster than expected (\(-9.7~\text{pixels/s}\)). Conversely, when converting motion into rhythm (Perform), they produced a slower beat than expected for the observed speed (\(+10.1~\text{pixels/s}\)). Furthermore, this underestimation in the Perform task significantly worsens as the stimulus speed increases, suggesting that the mental load and motor constraints of tapping become more pronounced at higher velocities. This indicates that, even though participants learned an explicit association between rhythm and speed, their speed reproduction was systematically biased depending on the direction of the transformation.

These findings suggest that, even after training, the average participant does not apply a perfectly symmetrical transformation between rhythm and speed across different sensory-motor channels. Instead, speed perception and control appear to be influenced by modality-specific constraints, reflecting differences in how timing information is processed and executed in auditory-motor versus visual-motor tasks. We propose this asymmetry stems from the cognitive demands of the two distinct cross-modal translations: the Interpret task (auditory discrete → motor continuous) may lead to overshooting, while the Perform task (visual continuous → motor discrete) requires a cognitive decomposition that results in a more conservative, slower output.

While the speed asymmetry represents a clear overall trend, it was not universal across all participants, with some showing negligible bias in one or both conditions (see Fig. \ref{fig:speeddiffuser}). This suggests that a subset of users was able to consistently map speed between modalities without a significant systematic error (P4, P14, P19).

When considering the direction of the velocity vector, the precision values in cross-modal conversion are similar in the Interpret ($13.9~\text{degrees}$) and in the Perform ($14.8~\text{degrees}$) tasks, and about as wide as the ``no-sail angle'' of $\pm 7~\text{degrees}$ around the main axes. So, when chasing a moving target as in TickTacking~\cite{rocchesso2024spacetime}, humans have to proceed in zigzag patterns not only because there are directions that are not physically achievable, but also because of the uncertainty in perception-action of direction through concurrent rhythms. The angle error, however, depended little on speed (see Section~\ref{sec:results}).

While diagonal directions (with identical IOIs) were expected to be a stable reference, the analysis showed that angle errors had only a marginal dependency on the angular deviation from the diagonal, whereas speed errors depended on it mildly in the Interpret task and markedly in the Perform task, where speed was increasingly underestimated as the direction approached the main axes.

Reaction time analysis revealed an ``axis advantage'': participants responded faster to stimuli directed near the main axes than to diagonal ones. This happens despite the fact that, for a given absolute value of speed, the two equal IOIs for a diagonal direction take shorter to be expressed than the two unequal IOIs corresponding to a direction closer to the main axes. This suggests that processing two competing rhythms of similar tempo may be more cognitively demanding than processing a pair of pulse sequences where one tempo is much faster than the other.
 
The separability of speed from direction was confirmed by some of the comments left by participants, who felt they were doing worse in speed reproduction when focusing more on direction. Indeed, the two quantities depend differently on the IOIs: direction on their ratio, speed on a nonlinear combination of their reciprocals.

\section{Limitations and Future Work}
While this study provides  measures of rhythm-based velocity perception and specification in a single laboratory configuration, certain methodological and demographic limitations outline the boundaries of its current generalizability and suggest distinct trajectories for future research.

First, the participant sample was limited in size ($N=20$) and predominantly composed of young, male individuals with musical training. An upper age limit of 50 years was set to reduce the risk of age-related high-frequency hearing loss. Future studies should recruit more diverse and gender-balanced cohorts, including non-musicians. Specifically, testing this paradigm with visually impaired individuals represents a relevant avenue for future validation, as they often exhibit enhanced auditory spatial cognition and might benefit from eyes-free rhythmic interfaces. Moreover, all results were obtained with one configuration: stylus responses on a tablet display, tapping on four arrow keys, circumaural headphones in a soundproof room, about ten minutes of training, and one auditory coding. Both tasks also relied on vision, for responding (Interpret) or for the stimulus (Perform), so that eyes-free use was not tested.

Second, regarding the sensory design, mapping the vertical axis to spectral brightness inherently creates a perceptual asymmetry with horizontal spatial panning. This asymmetry may have driven most of the discrete directional errors (flips). It parallels the asymmetry of human spatial hearing, in which localization resolution is higher in azimuth than in elevation~\cite{hermes2023perceptual}. Because elevation perception relies on spectral filtering (pinna cues), mapping the vertical axis to spectral brightness has a perceptual rationale, but it remains a design choice whose effects this experiment cannot isolate. With tonal stimuli, pitch and brightness are coupled factors for eliciting spatially vertical response codes~\cite{pitteri2021}, so it may well be possible that using notes that differ in pitch as well as in brightness, instead of dull and bright noise pulses, would reduce vertical flips. Moreover, the design does not exclude biases induced by the fixed cues, such as the association of higher pitch (and possibly brightness) with faster motion~\cite{zhang2021}, or loudness differences between monaural and diotic streams. A control with swapped cue assignments and matched loudness would address these biases.

Third, the Perform task does not test the concurrent production of rhythms: each axis was specified by a single IOI, the second duplet being tapped after the first, and concurrency existed only in the output of the system. Its results characterize the open-loop, sequential specification of a rhythmically encoded velocity vector. An alternative design would enforce simultaneous production of the two IOIs, for example bimanually. However, concurrent bimanual rhythms tend to be produced as a single integrated pattern rather than by two independent timekeepers~\cite{Klapp01121998}, so the ability to produce two arbitrary tempi at once is limited, and degraded performance would be expected.

Finally, drawing IOI values from independent uniform distributions inherently yields a non-uniform probability density function over the resulting speeds and angles. Because the IOIs are bounded by the system's operational tempo, near-cardinal directions are naturally omitted (defining a ``no-sail'' zone of about $7^\circ$ around the principal axes), and the stimulus density heavily peaks around the $45^\circ$ diagonals. This reflects the intrinsic nature of the proposed cross-modal mapping: the interaction is fundamentally driven by time intervals, and users perceive and produce rhythms, not Cartesian coordinates. Therefore, our continuous precision metrics are bound to this IOI-centric distribution. To verify how precision holds across the entirety of the reachable vector space, future experimental designs could enforce a flat, uniform sampling directly over the viable target angles, to explicitly probe human performance near these specific system boundaries.

\section{Conclusions}
Overall, for the interface configuration and sample tested, the study shows that the velocity of objects moving on a plane can be perceived through concurrent polytemporal pulse sequences and specified by sequentially tapping one rhythmic cell per axis; it provides measures of precision and accuracy in such acts. Perception cannot be considered as direct, as it requires identifying the two streams and interpreting their tempi, but it is achievable, with the accuracy and precision reported here, after about ten minutes of training. It may be the case that highly trained persons interpret and specify rhythmic sequences more rapidly and accurately. The order in which the two tasks were performed had no significant effect on accuracy, so no skill transfer between interpreting and specifying rhythms was detected in this sample.

Finally, we outline potential practical implications of rhythm-based velocity control, which are targets for future validation. In particular, we consider contexts in which sliders or knobs are impractical, such as eyes-free navigation, situations of visual overload (e.g., while driving), and the design of inclusive interfaces for visually impaired users. Even hearing impaired persons could use rhythm-based velocity control, as concurrent and distinguishable rhythms may be conveyed through a set of distinct tactile actuators. The control actions are discrete and sparse, and they are exerted at a small number of interaction points, that are the four directional keys in this study, but can be reduced to just two buttons if the four directions are properly encoded into button combinations~\cite{rocchesso2024spacetime}. In these and other scenarios, rhythmic control could offer an alternative: it would allow discrete, inertial interactions that need not rely on continuous visual attention, which could make it suited to wearable devices and other ubiquitous interfaces. 

To successfully deploy these ubiquitous interfaces, however, further investigation must consider the evolution of user performance over time. While our study captured a rapid baseline proficiency after only ten minutes of practice, continuous usage in real-world tasks will likely alter the cognitive demands of the interaction. Longitudinal studies and long-term training evaluations are necessary to understand how extended exposure affects precision and accuracy. Extended practice may automate the cognitive decomposition of overlapping rhythms, potentially mitigating the modality-specific speed biases observed in our initial testing. Understanding these long-term learning curves will be crucial to fully realize the potential of rhythm-based spatial navigation as a robust, continuous, and intuitive interaction mechanism.

\section*{Acknowledgment}
We are grateful to Giorgio Presti for his co-supervision and initial reporting.
The study was funded by the European Union - NextGenerationEU, Mission 4 Component 1 (CUP B53D23013150006).

\bibliographystyle{IEEEtran}
\bibliography{sample-base}

\appendix
\input{supplementary.tex}

\end{document}

%% file: supplementary.tex
\section*{Overview}
This document contains supplementary materials related to the article entitled: ``Interpreting and Specifying Rhythmically Encoded Motion Direction and Speed". Experimental data and analysis scripts can be found at \url{https://github.com/bellinux/onebutton/tree/main/SpeedAsRhythm}.

\section{Distributions of stimuli}

Let $\Delta t_x$ be the random variable representing the Inter-Onset Interval along the $x$ axis. It is uniformly distributed between $ \Delta t_1= 200~\text{ms} $ and $ \Delta t_2 = 1600~\text{ms} $: $\Delta t_x \sim \mathcal{U}(\Delta t_1, \Delta t_2)$. The velocity component (in pixels per second) along the $x$ axis is proportional to the reciprocal of the IOI: $v_x = \frac{c}{\Delta t}$, where $c$ is a scaling constant that in this study is set to $30$ pixels. The probability density function (pdf) of the reciprocal distribution $v_x$ is 
\begin{equation}
f_{v_x}(v) = \frac{c}{\Delta t_2 - \Delta t_1} \frac{1}{v^2} , \, \text{for} \, v \in \left[\frac{c}{\Delta t_2}, \frac{c}{\Delta t_1} \right].
\label{fig:f_vx}
\end{equation}
The square magnitude of velocity is the sum of the identical and independently distributed random variables $v^2_x$ and $v^2_y$, and its pdf is the convolution of the pdfs of the summands. To simplify formulas we may neglect the  upper bound, and consider only the lower bound $s_1 = \frac{c^2}{{\Delta t_2}^2}$ for square of speed along the axis (inversely proportional to the square of the largest possible IOI). In such case, the speed magnitude random variable has (simplified) pdf 
\begin{equation}\label{simplifiedPdf}
f_v(v) = \frac{2 \sqrt{s_1} (v^2 - 2 s_1)}{v^3 \sqrt{v^2 - s_1}} \, , v \ge \sqrt{2 s_1} . 
\end{equation}

\begin{figure}[h]
  \centering
  \includegraphics[width=\columnwidth]{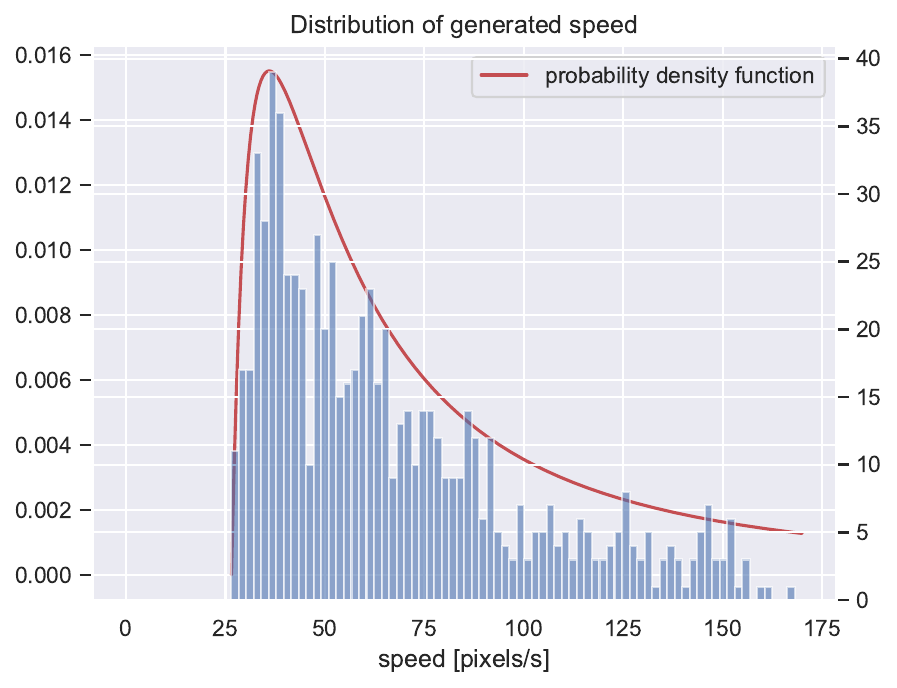}
  \caption{Histogram of the distribution of the generated speed values, as from the uniform distributions of IOIs used in the Interpret task. A simplified reference probability density function is superimposed as a red line.}
  \label{fig:SpeedDistribution}
\end{figure}

With a lower bound equal to $\sqrt{2 s_1} = \sqrt{2 30^2 / 1.6^2} = 26.5$, such pdf is displayed in Fig.~\ref{fig:SpeedDistribution}, together with the histogram of the speed values used for the Interpret task.
From the simplified pdf~(\ref{simplifiedPdf}), the median value of speed can be computed, and it turns out to be $\frac{c}{\Delta t_2} \left( \sqrt{6} + \sqrt{2} \right) = 72.44$ pixels per second.

The angle of the velocity vector is the random variable $\theta = \arctan\frac{v_y}{v_x} = \arctan\frac{\Delta t_x}{\Delta t_y}$, which has  a lower bound at $\arctan\frac{min({v_y})}{max({v_x})}$ and an upper bound at $\arctan\frac{max({v_y})}{min({v_x})}$. If minimum and maximum velocities, along the axes, are respectively $c/\Delta t_2 = 18.75$ and $c/\Delta t_1 = 150$ pixels/s, the boundary angles are about $7$ and $83$ degrees in the first quadrant. The maximum probability density will be found at $45$ degrees, along the diagonal.

The probability density function of $\theta$ can be found by integration in polar coordinates, with respect to radius $r$ and for a given $\theta$, of the uniform two-variable distribution between bounds ${\Delta t_1}$ and ${\Delta t_2}$, which has amplitude $\frac{1}{(\Delta t_2 - \Delta t_1)^2}$:
\begin{equation}
\begin{split}
f_v(\theta) & = \int_{\frac{\Delta t_1}{\sin\theta}}^{\frac{\Delta t_2}{\cos\theta}} \frac{r}{(\Delta t_2 - \Delta t_1)^2} dr =  \frac{1}{(\Delta t_2 - \Delta t_1)^2} \left[ \frac{r^2}{2} \right]_{\frac{\Delta t_1}{\sin\theta}}^{\frac{\Delta t_2}{\cos\theta}} \\ & =  \frac{1}{2 (\Delta t_2 - \Delta t_1)^2} \left(\frac{\Delta t_2^2}{\cos^2\theta} - \frac{\Delta t_1^2}{\sin^2\theta}\right). 
\end{split}
\label{angleDistribution}
\end{equation}

\begin{figure}[h]
  \centering
  \includegraphics[width=\columnwidth]{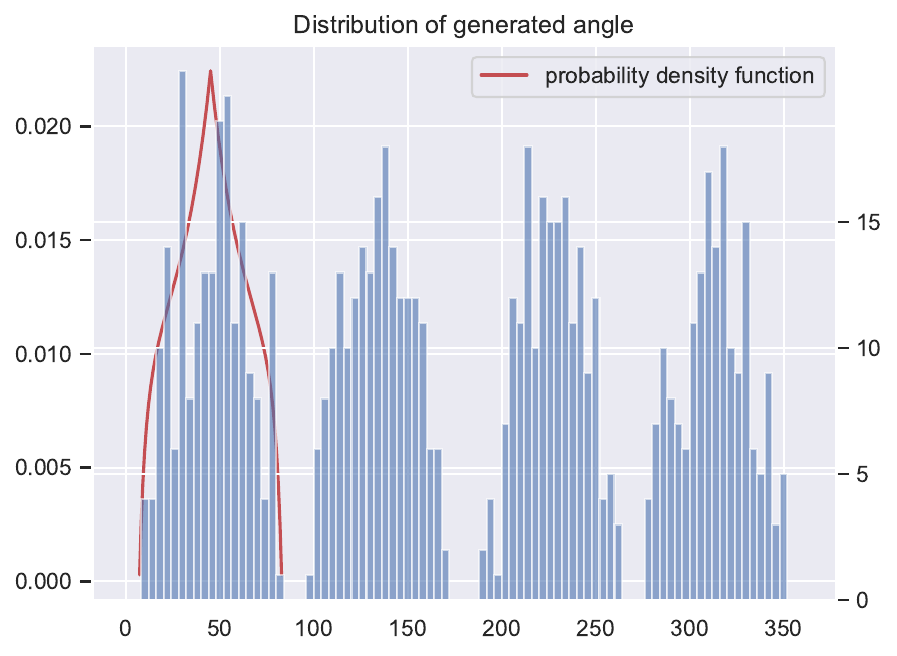}
  \caption{
  Histogram of the distribution of the generated angle values, as from the uniform distributions of IOIs used in the Interpret task. A transformed uniform ratio distribution is superimposed as a red line, for angles in the first quadrant only.
  }
  \label{fig:AngleDistribution}
\end{figure}

In this way, the probability density function can be computed for $\theta$ in the first quadrant and repeated by symmetry. The resulting transformed uniform ratio distribution is displayed in~Fig.~\ref{fig:AngleDistribution}, together with the histogram of the angle values used for the Interpret task. In the two-stage cognitive process, stage 1 selects one of the four lobes, and stage 2 estimates the angular value within the selected lobe.

\section{Speed dependency of errors}
In this section we analyze how interpreted and performed trajectories differ from their respective stimulus trajectories, in terms of speed and direction, as a function of the stimulus speed. 

\subsection{Speed error vs Speed}
\textbf{How does the error in matching a target speed change when the target itself moves faster? Does this happen in both the Interpret and Perform tasks?}
\setlength{\parskip}{1em}

\begin{figure}[h]
  \centering
  \includegraphics[width=\columnwidth]{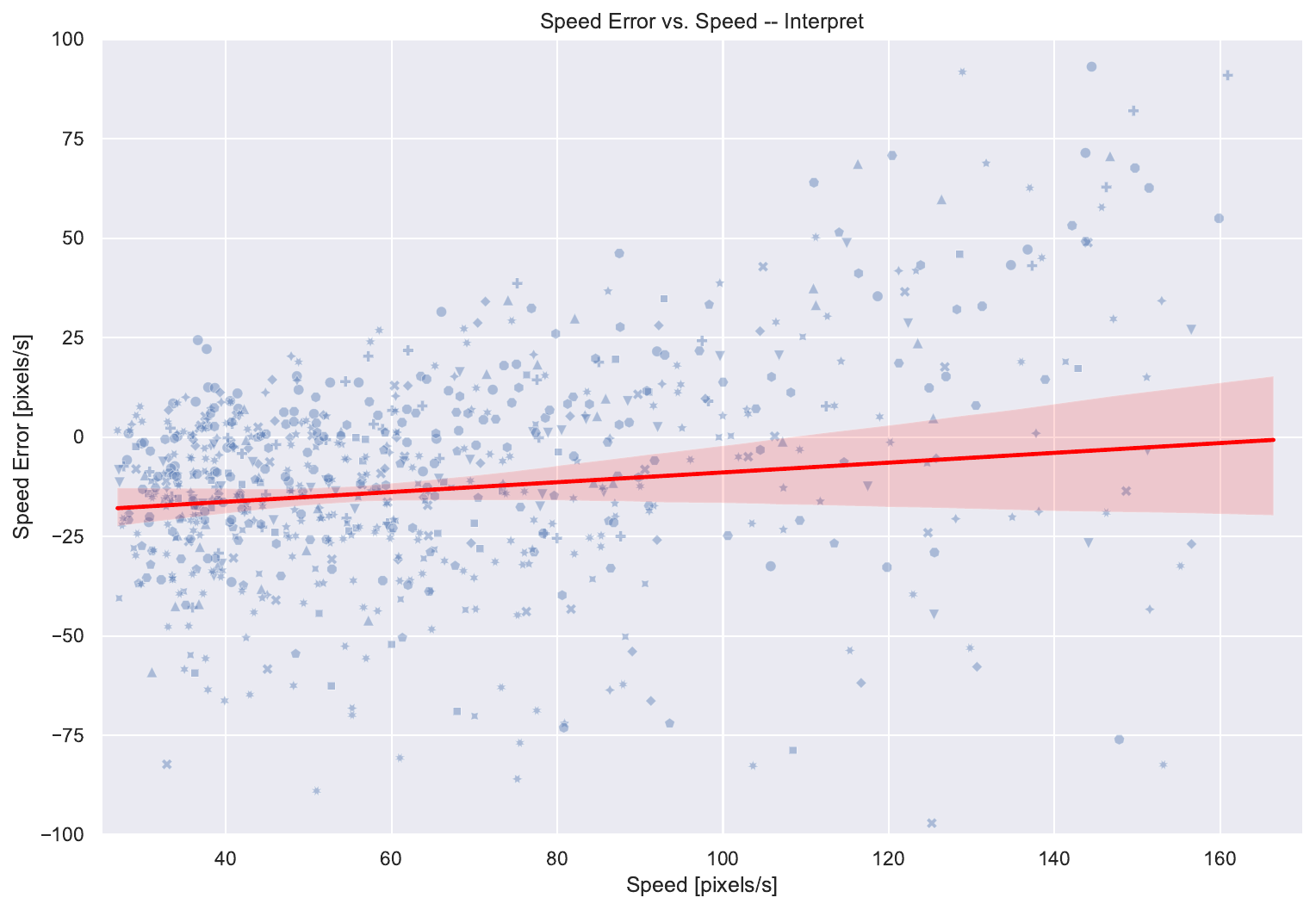}
  \caption  {Dependency of speed error (display limited to $\pm 100\text{pixels/s}$) on stimulus speed, in the Interpret task. The population-level regression line is displayed in red, with $95\%$ confidence band of the entire line. }
  \label{fig:speedErrorInterpret_onSpeed_mixed}
\end{figure}

Considering the speed error as the difference between the speed of the stimulus and the speed of the response, we can see in  Fig.~\ref{fig:speedErrorInterpret_onSpeed_mixed}  the error as a function of the speed encoded in the stimulus rhythm, for the Interpret task. 
The results of a mixed linear model, with speed as a fixed effect and participant as a random effect, are summarized in Table~\ref{tab:MLM_onSpeed_interpret}.

At a hypothetical speed zero we find the negative regression intercept, showing that the speed is perceived and reproduced with stylus, on average, $21.049~\text{pixels/s}$ faster than the stimulus ($p < 0.001$). The 95\% confidence interval of speed intercept is $[-29.152, -12.945]$. The slope of the regression line is $0.120$ ($p=0.004$), with 95\% confidence interval $ [0.037, 0.202] $.

The standard deviation of the random intercepts across the 20 participants is $12.1~\text{pixels}/\text{s}$, thus indicating that there are large individual differences between participants in their overall tendency to overestimate speed. 

\begin{table*}[b]
    \centering
    \begin{tabular}{||p{4.6cm}|c|c|c|c c||} \hline
                    & Coef. & Std.Err. &  p & [0.025 & 0.975]\\ \hline \hline
 Intercept    &      -21.049  &  4.135  & 0.000 & -29.152 & -12.945 \\ \hline
 Slope &  0.120  &  0.042 & 0.004   & 0.037  & 0.202 \\ \hline
Variance of intercepts   &       146.569  &   1.611  & & & \\ \hline
    \end{tabular}
    \caption{Interpret task: Statistical output of a mixed linear model with random intercepts, with speed error as dependent variable, stimulus speed as independent variable, and participant as random effect. }
    \label{tab:MLM_onSpeed_interpret}
\end{table*}

\begin{figure}[t]
  \centering
  \includegraphics[width=\columnwidth]{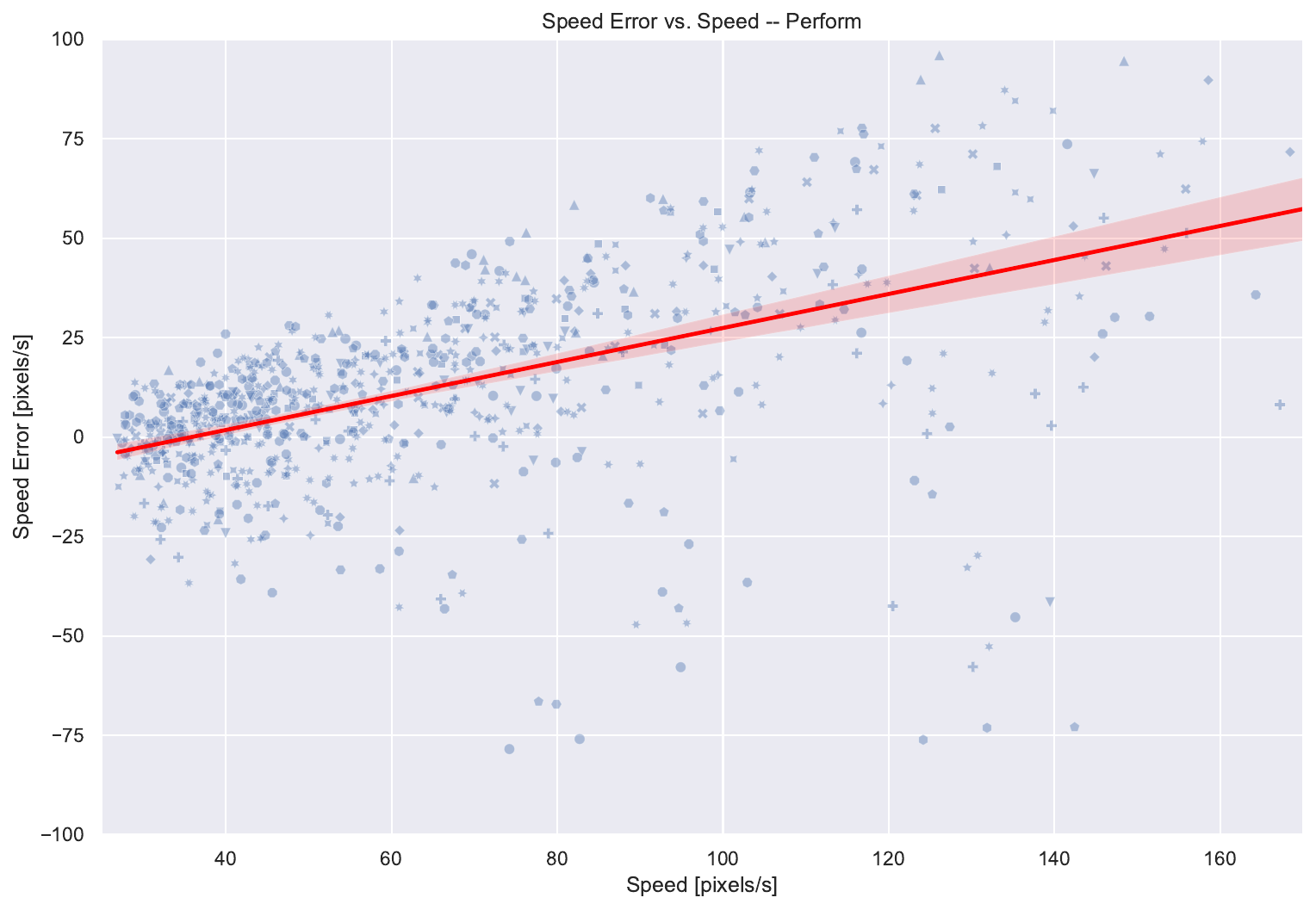}
  \caption  {Dependency of speed error (display limited to $\pm 100\text{pixels/s}$) on stimulus speed, in the Perform task. The population-level regression line is displayed in red, with $95\%$ confidence band of the entire line. Different participants are associated to different symbols. }
  \label{fig:speedErrorPerform_onSpeed_mixed}
\end{figure}

Fig.~\ref{fig:speedErrorPerform_onSpeed_mixed} displays the speed error as a function of the speed encoded in the stimulus rhythm, for the Perform task. 
The results of a mixed linear model, with speed as a fixed effect and participant as a random effect, are summarized in Table~\ref{tab:MLM_onSpeed_perform}.

At a hypothetical speed zero we find the negative regression intercept, showing that the speed is perceived and reproduced by tapping, on average, $15.046~\text{pixels/s}$ faster than the stimulus ($p < 0.001$). The 95\% confidence interval of speed intercept is $[-19.460, -10.632]$. 
The slope of the regression line is $0.423$ ($p<0.001$), large enough to tell that the response is actually slower than the stimulus at most values of speed, with a speed error that becomes larger in magnitude as motion gets faster. The 95\% confidence interval of slope is $ [0.376, 0.470] $.
The standard deviation of the random intercepts across the 20 participants is $6.3~\text{pixels}/\text{s}$, showing a modest variability among participants in their speed offset.

\begin{table*}[b]
    \centering
    \begin{tabular}{||p{4.6cm}|c|c|c|c c||} \hline
                    & Coef. & Std.Err. &  p & [0.025 & 0.975]\\ \hline \hline
 Intercept    &      -15.046  &  2.252  & 0.000 & -19.460 & -10.632 \\ \hline
 Slope &  0.423  &  0.024 & 0.000   & 0.376  & 0.470 \\ \hline
Variance of intercepts    &       39.788  &   0.788  & & & \\ \hline
    \end{tabular}
    \caption{Perform task: Statistical output of a mixed linear model with random intercepts, with speed error as dependent variable, stimulus speed as independent variable, and participant as random effect. }
    \label{tab:MLM_onSpeed_perform}
\end{table*}


\subsection{Angle error vs Speed}
\textbf{Does the speed of a moving target affect how accurately people can judge its direction? Is this different for the Interpret and Perform tasks?}
\setlength{\parskip}{1em}

\begin{figure}[t]
  \centering
  \includegraphics[width=\columnwidth]{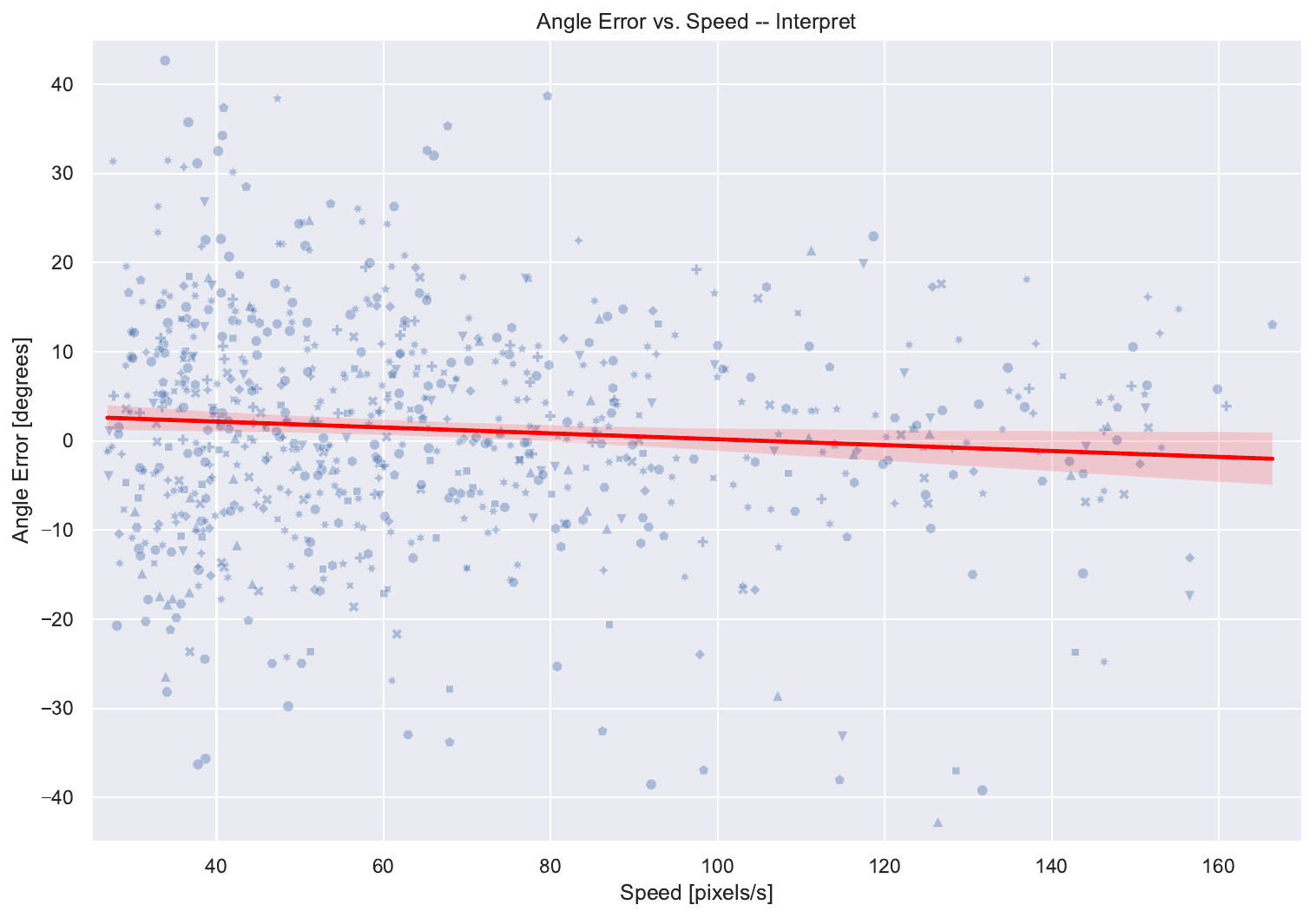}
  \caption  {Dependency of angle error on stimulus speed, in the Interpret task. The population-level regression line is displayed in red, with $95\%$ confidence band of the entire line. Different participants are associated to different symbols. }
  \label{fig:angleErrorInterpret_onSpeed_mixed}
\end{figure}

Fig.~\ref{fig:angleErrorInterpret_onSpeed_mixed} displays the angle error (with a positive sign if the response leans more towards the horizontal axis) as a function of the speed encoded in the stimulus rhythm, for the Interpret task. 
The results of a mixed linear model, with speed as a fixed effect and participant as a random effect, are summarized in Table~\ref{tab:MLM_angle_onSpeed_interpret}.

At a hypothetical speed zero we find the regression intercept, showing that the angle is perceived and reproduced with stylus, on average, $3.331~\text{degrees}$ closer to the horizontal axis ($p < 0.01$). The 95\% confidence interval of angle intercept is $[0.853, 5.809]$. 
The slope of the regression line is as small as $-0.031$ ($p=0.028$), showing that the angle error slightly decreases as the rhythm gets faster. The 95\% confidence interval of slope is $ [-0.059, -0.003] $.
The standard deviation of the random intercepts across the 20 participants is $3.2~\text{degrees}$, showing a small variability among participants in their angle offset.

\begin{table*}[b]
    \centering
    \begin{tabular}{||p{4.6cm}|c|c|c|c c||} \hline
                    & Coef. & Std.Err. &  p & [0.025 & 0.975]\\ \hline \hline
 Intercept    &      3.331  &  1.265  & 0.008 & 0.853 & 5.809 \\ \hline
 Slope &  -0.031  &  0.014 & 0.028   & -0.059  & -0.003 \\ \hline
Variance of intercepts    &       10.054  &   0.372  & & & \\ \hline
    \end{tabular}
    \caption{Interpret task: Statistical output of a mixed linear model with random intercepts, with angle error as dependent variable, stimulus speed as independent variable, and participant as random effect. }
    \label{tab:MLM_angle_onSpeed_interpret}
\end{table*}

\begin{figure}[t]
  \centering
  \includegraphics[width=\columnwidth]{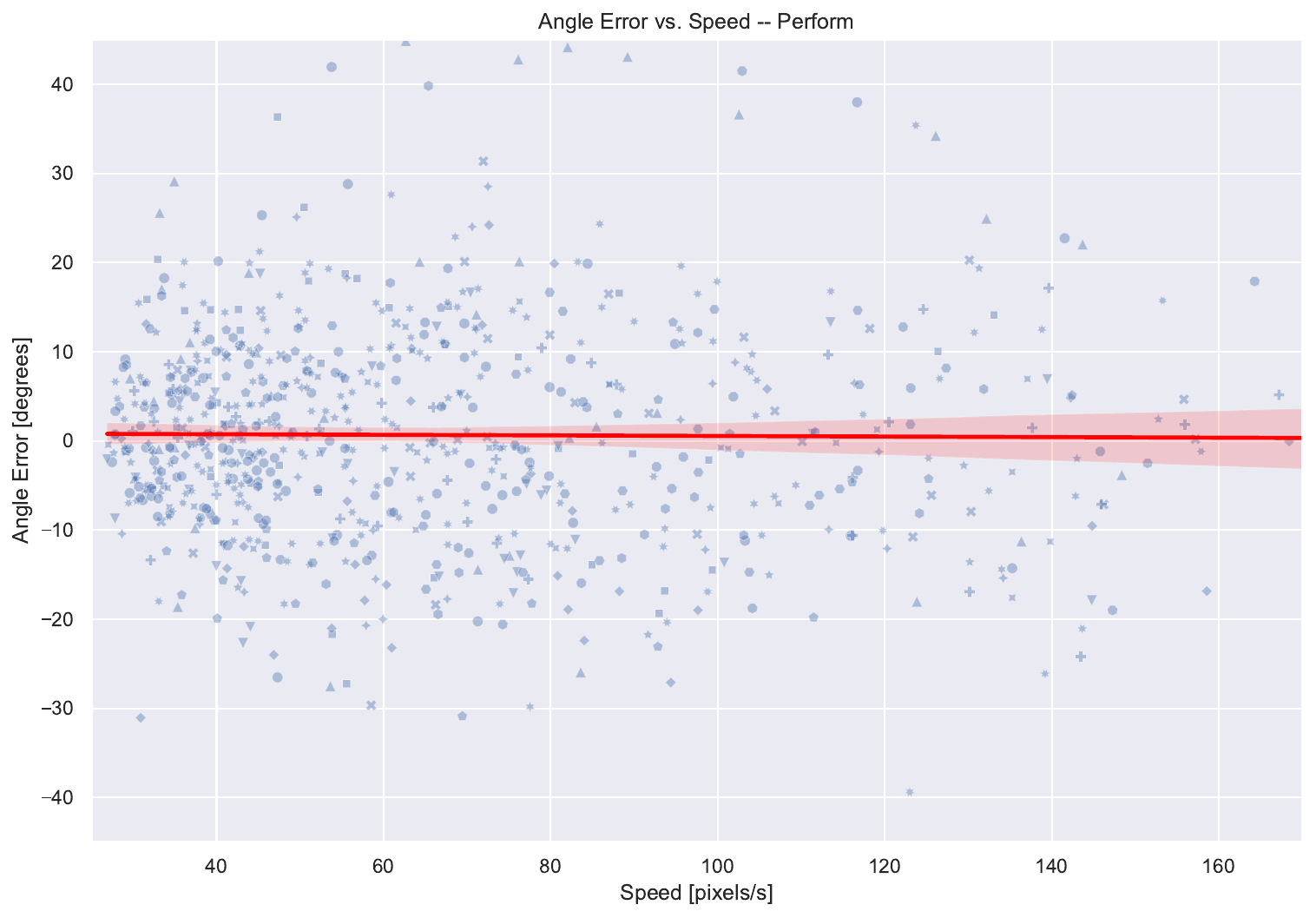}
  \caption  {Dependency of angle error on stimulus speed, in the Perform task. The population-level regression line is displayed in red, with $95\%$ confidence band of the entire line. Different participants are associated to different symbols. }
  \label{fig:angleErrorPerform_onSpeed_mixed}
\end{figure}

Fig.~\ref{fig:angleErrorPerform_onSpeed_mixed} displays the angle error (with a positive sign if the response leans more towards the horizontal axis) as a function of the stimulus speed, for the Perform task. 
The results of a mixed linear model, with speed as a fixed effect and participant as a random effect, are summarized in Table~\ref{tab:MLM_angle_onSpeed_perform}.

At a hypothetical speed zero we find the regression intercept, showing that the angle is perceived and reproduced by tapping, on average, $0.913~\text{degrees}$ closer to the horizontal axis, although such offset is not significant. The 95\% confidence interval of angle intercept is $[-1.368, 3.195]$. 
The slope of the regression line is as small as $-0.004$ (n.s.), showing that the angle error substantially remains close to zero. The 95\% confidence interval of slope is $ [-0.031, 0.023] $.
The standard deviation of the random intercepts across the 20 participants is $2.6~\text{degrees}$, showing little variability among participants in their angle offset.

\begin{table*}[b]
    \centering
    \begin{tabular}{||p{4.6cm}|c|c|c|c c||} \hline
                    & Coef. & Std.Err. &  p & [0.025 & 0.975]\\ \hline \hline
 Intercept    &      0.913  &  1.164  & 0.433 & -1.368 & 3.195 \\ \hline
 Slope &  -0.004  &  0.014 & 0.784   & -0.031  & 0.023 \\ \hline
Variance of intercepts    &       6.744  &   0.283  & & & \\ \hline
    \end{tabular}
    \caption{Perform task: Statistical output of a mixed linear model with random intercepts, with angle error as dependent variable, stimulus speed as independent variable, and participant as random effect. }
    \label{tab:MLM_angle_onSpeed_perform}
\end{table*}



\section{Angle dependency of errors}
In this section we analyze how interpreted and performed trajectories differ from their respective stimulus trajectories, in terms of speed and direction, as a function of the stimulus angle. 

\subsection{Speed error vs deviation from diagonal}
\textbf{Does the direction of a target affect how accurately people judge its speed? Specifically, is it harder to get the speed right when the target moves closer to the main up/down or left/right axes compared to when it moves diagonally?}

\setlength{\parskip}{1em}

\begin{figure}[t]
  \centering
  \includegraphics[width=\columnwidth]{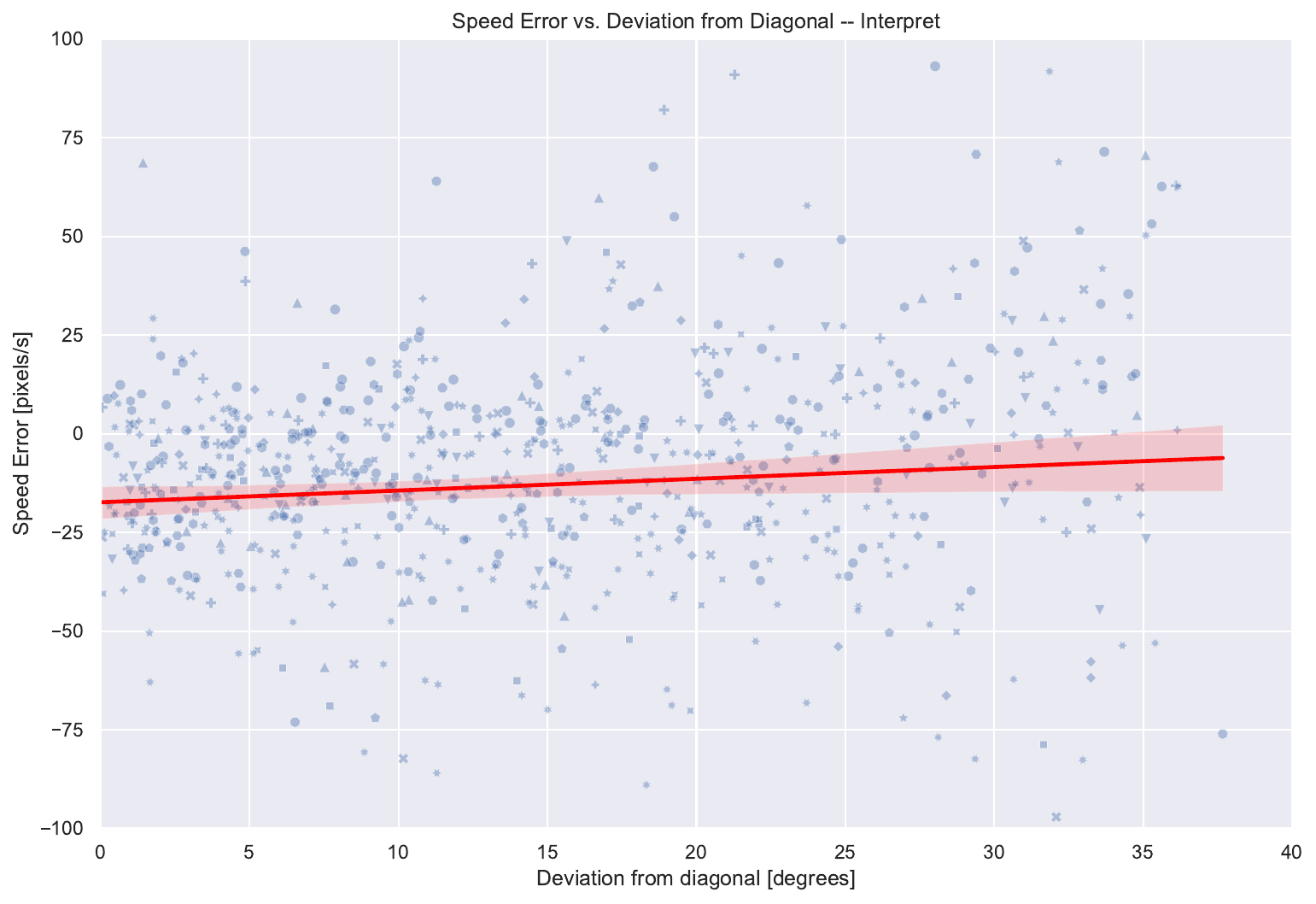}
  \caption  {Dependency of speed error (display limited to $\pm 100\text{pixels/s}$) on deviation of stimulus direction from diagonal, in the Interpret task. The population-level regression line is displayed in red, with $95\%$ confidence band of the entire line. Different participants are associated to different symbols. }
  \label{fig:speedErrorInterpret_mixed}
\end{figure}

Considering the speed error as the difference between the speed of the stimulus and the speed of the response, we can plot the speed error as a function of the angular deviation from diagonal.
Fig.~\ref{fig:speedErrorInterpret_mixed} shows how the speed error varies as a function of the target direction angle in the Interpret task. 
The results of a mixed linear model, with angular deviation as a fixed effect and participant as a random effect, are summarized in Table~\ref{tab:MLM_interpret}.

When the stimulus rhythm represents movement along a perfect diagonal angle, the speed is perceived and reproduced with stylus, on average, $17.72~\text{pixels/s}$ faster than the stimulus ($p < 0.001$). The 95\% confidence interval of speed error for diagonal rhythms is $[-24.920, -10.516]$.
The slope of the regression line is $0.317~\text{pixels/s/degree}$ ($p=0.023$), thus showing a mild decrease in interpreted speed for increasing deviation from diagonal. 
The 95\% confidence interval of slope is $ [0.044, 0.589] $.
The standard deviation of the random intercepts across the 20 participants is $12.2~\text{pixels}/\text{s}$, thus indicating that there are large individual differences between participants in their overall tendency to overestimate speed. 

\begin{table*}[b]
    \centering
    \begin{tabular}{||p{4.6cm}|c|c|c|c c||} \hline
                    & Coef. & Std.Err. &  p & [0.025 & 0.975]\\ \hline \hline
 Intercept    &      -17.718  &  3.674  & 0.000 & -24.920 & -10.516 \\ \hline
 Slope &  0.317  &  0.139 & 0.023   & 0.044  & 0.589 \\ \hline
Variance of intercepts    &       149.104  &   1.631  & & & \\ \hline
    \end{tabular}
    \caption{Interpret task: Statistical output of a mixed linear model with random intercepts, with speed error as dependent variable, angle deviation from diagonal as independent variable, and participant as random effect. }
    \label{tab:MLM_interpret}
\end{table*}

\begin{figure}[t]
  \centering
  \includegraphics[width=\columnwidth]{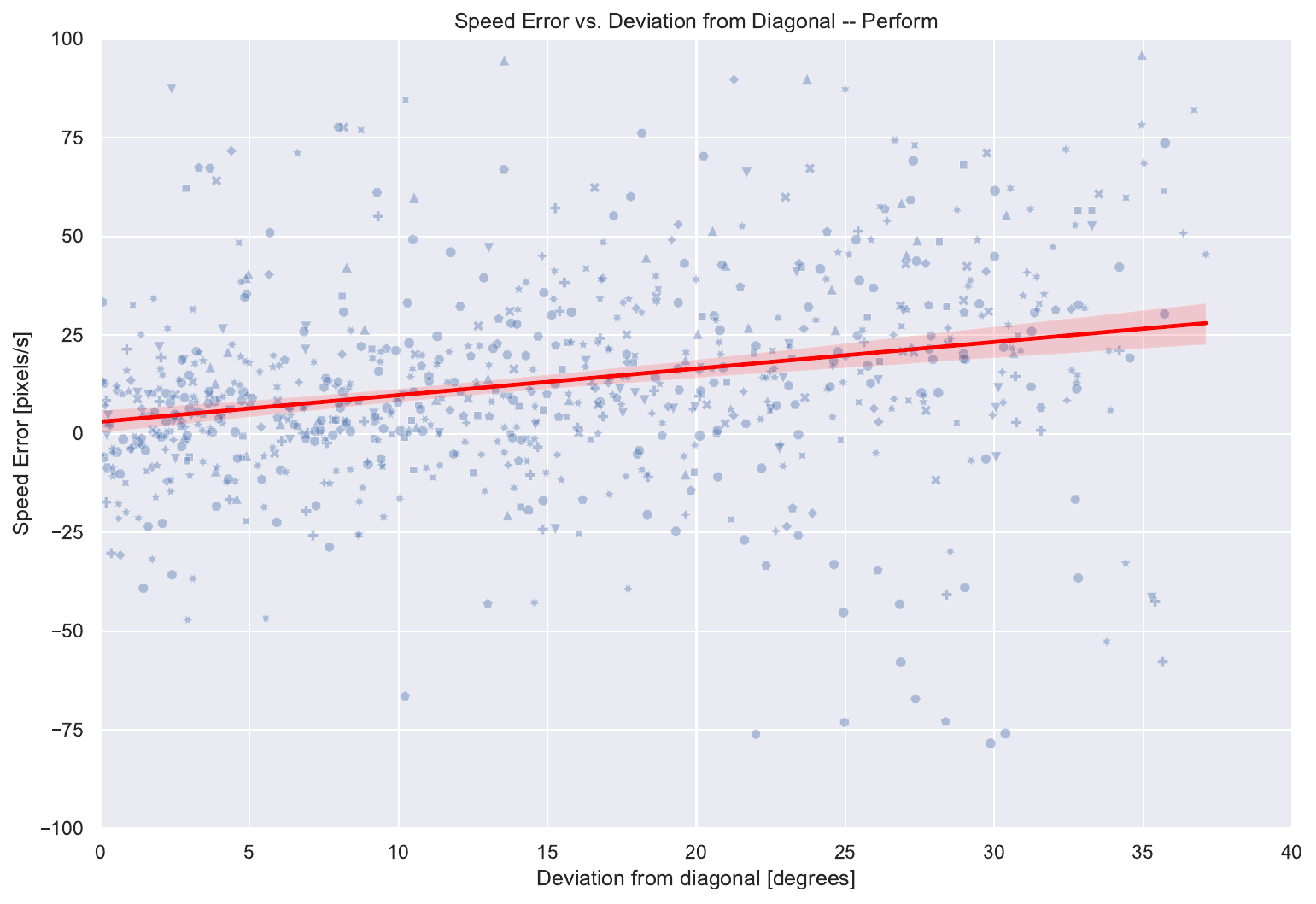}
  \caption  {Dependency of speed error (display limited to $\pm 100\text{pixels/s}$) on deviation of stimulus direction from diagonal, in the Perform task. The population-level regression line is displayed in red, with $95\%$ confidence band of the entire line. Different participants are associated to different symbols. }
  \label{fig:speedErrorPerform_mixed}
\end{figure}

Fig.~\ref{fig:speedErrorPerform_mixed} shows how the speed error varies as a function of the stimulus direction angle in the Perform task. 
The results of a mixed linear model, with angular deviation as a fixed effect and participant as a random effect, are summarized in Table~\ref{tab:MLM_perform}.

When the displayed movement occurs along a perfect diagonal angle, the speed is perceived and performed by tapping, on average, $3.210~\text{pixels/s}$ slower than the stimulus, but the difference is not significantly different from zero. The 95\% confidence interval of speed error for diagonal rhythms is $[-1.019, 7.439]$.
The slope of the regression line is $0.661~\text{pixels/s/degree}$ ($p<0.001$), thus meaning that the speed error becomes larger in magnitude as the angle moves away from the diagonal. The 95\% confidence interval of slope is $ [0.489, 0.833] $.
The standard deviation of the random intercepts across the 20 participants is $6.6~\text{pixels}/\text{s}$, thus indicating that the individual differences between participants in their overall tendency is modest. 

\begin{table*}[t]
    \centering
    \begin{tabular}{||p{4.6cm}|c|c|c|c c||} \hline
                    & Coef. & Std.Err. &  p & [0.025 & 0.975]\\ \hline \hline
 Intercept    &      3.210  &  2.158  & 0.137 & -1.019 & 7.439 \\ \hline
 Slope &  0.661  &  0.088 & 0.000   & 0.489  & 0.833 \\ \hline
Variance of intercepts    &       44.035  &   0.793  & & & \\ \hline
    \end{tabular}
    \caption{Perform task: Statistical output of a mixed linear model with random intercepts, with speed error as dependent variable, angle deviation from diagonal as independent variable, and participant as random effect. }
    \label{tab:MLM_perform}
\end{table*}


\subsection{Angle error vs deviation from diagonal}

\textbf{Are some directions easier to get right than others? In particular, are diagonal movements judged more accurately than movements along the main up/down or left/right axes in both the Interpret and Perform tasks?}

\setlength{\parskip}{1em}

\begin{figure}[t]
  \centering
  \includegraphics[width=\columnwidth]{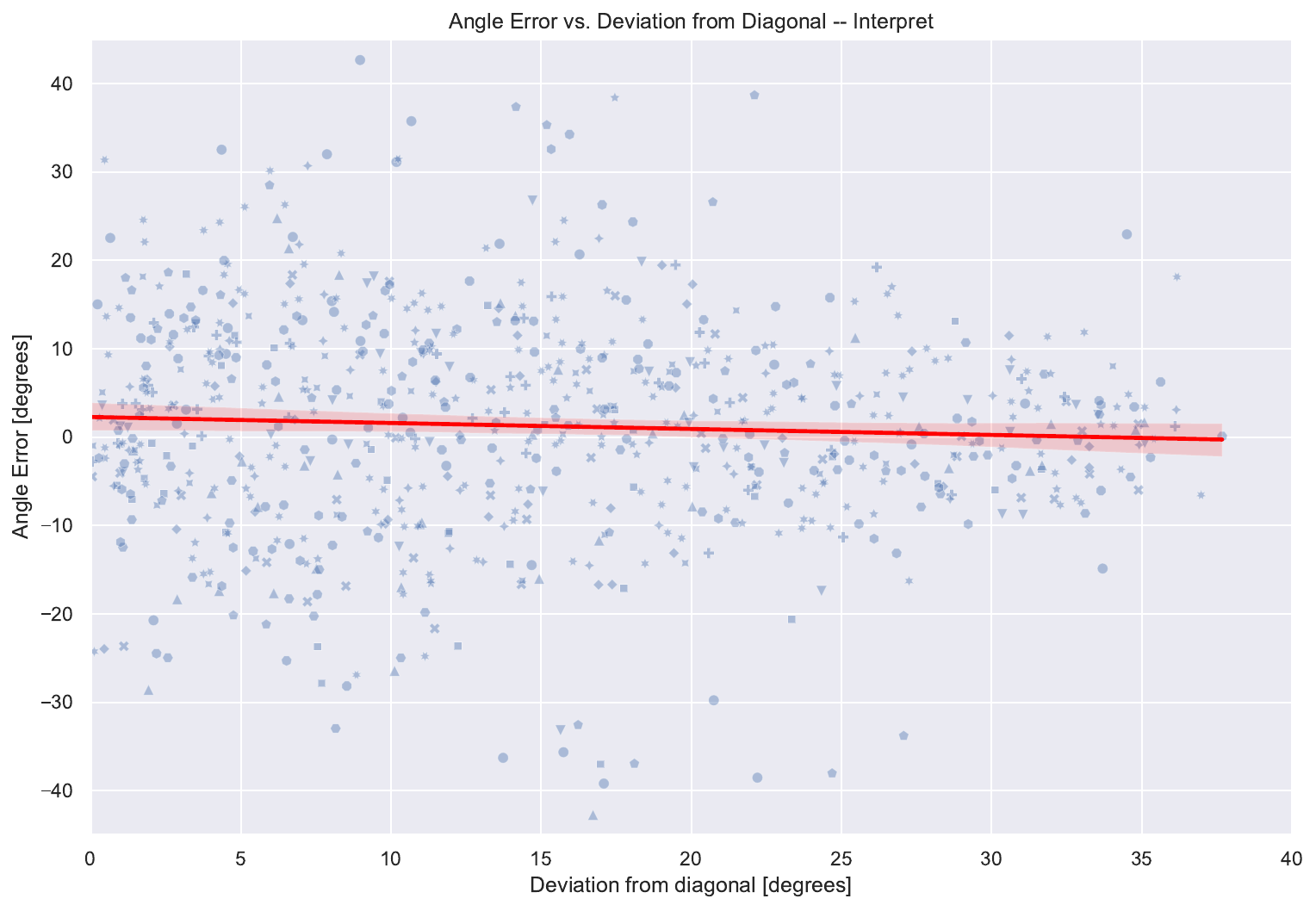}
  \caption  {Dependency of angle error (display limited to $\pm 45\text{degrees}$) on deviation of stimulus direction from diagonal, in the Interpret task. The population-level regression line is displayed in red, with $95\%$ confidence band of the entire line. Different participants are associated to different symbols. }
  \label{fig:angleErrorInterpret_mixed}
\end{figure}

Let us consider the angle error as the difference between the angle of the stimulus and the angle of the response, with a positive sign if the response leans more towards the horizontal axis, and with a negative sign if the response leans more towards the vertical axis. 
Fig.~\ref{fig:angleErrorInterpret_mixed} shows how the angle error varies as a function of the stimulus direction angle in the Interpret task. 
The results of a mixed linear model, with angular deviation as a fixed effect and participant as a random effect, are summarized in Table~\ref{tab:MLM_angle_interpret}.

When the stimulus rhythm represents movement along a perfect diagonal angle, the angle is perceived and reproduced with stylus, on average, $2.212~\text{degrees}$ ($p=0.042$) closer to the horizontal axis than the stimulus. The 95\% confidence interval of angle error for diagonal rhythms is $[0.075, 4.349]$.
The slope of the regression line is $-0.065~\text{degrees/degree}$ (n.s.). The 95\% confidence interval of slope is $ [-0.156, 0.027] $.
The standard deviation of the random intercepts across the 20 participants is $3.2~\text{degrees}$.

\begin{table*}[b]
    \centering
    \begin{tabular}{||p{4.6cm}|c|c|c|c c||} \hline
                    & Coef. & Std.Err. &  p & [0.025 & 0.975]\\ \hline \hline
 Intercept    &      2.212  &  1.090  & 0.042 & 0.075 & 4.349 \\ \hline
 Slope &  -0.065  &  0.047 & 0.166   & -0.156  & 0.027 \\ \hline
Variance of intercepts    &       10.197  &   0.376  & & & \\ \hline
    \end{tabular}
    \caption{Interpret task: Statistical output of a mixed linear model with random intercepts, with angle error as dependent variable, angle deviation from diagonal as independent variable, and participant as random effect. }
    \label{tab:MLM_angle_interpret}
\end{table*}

\begin{figure}[t]
  \centering
  \includegraphics[width=\columnwidth]{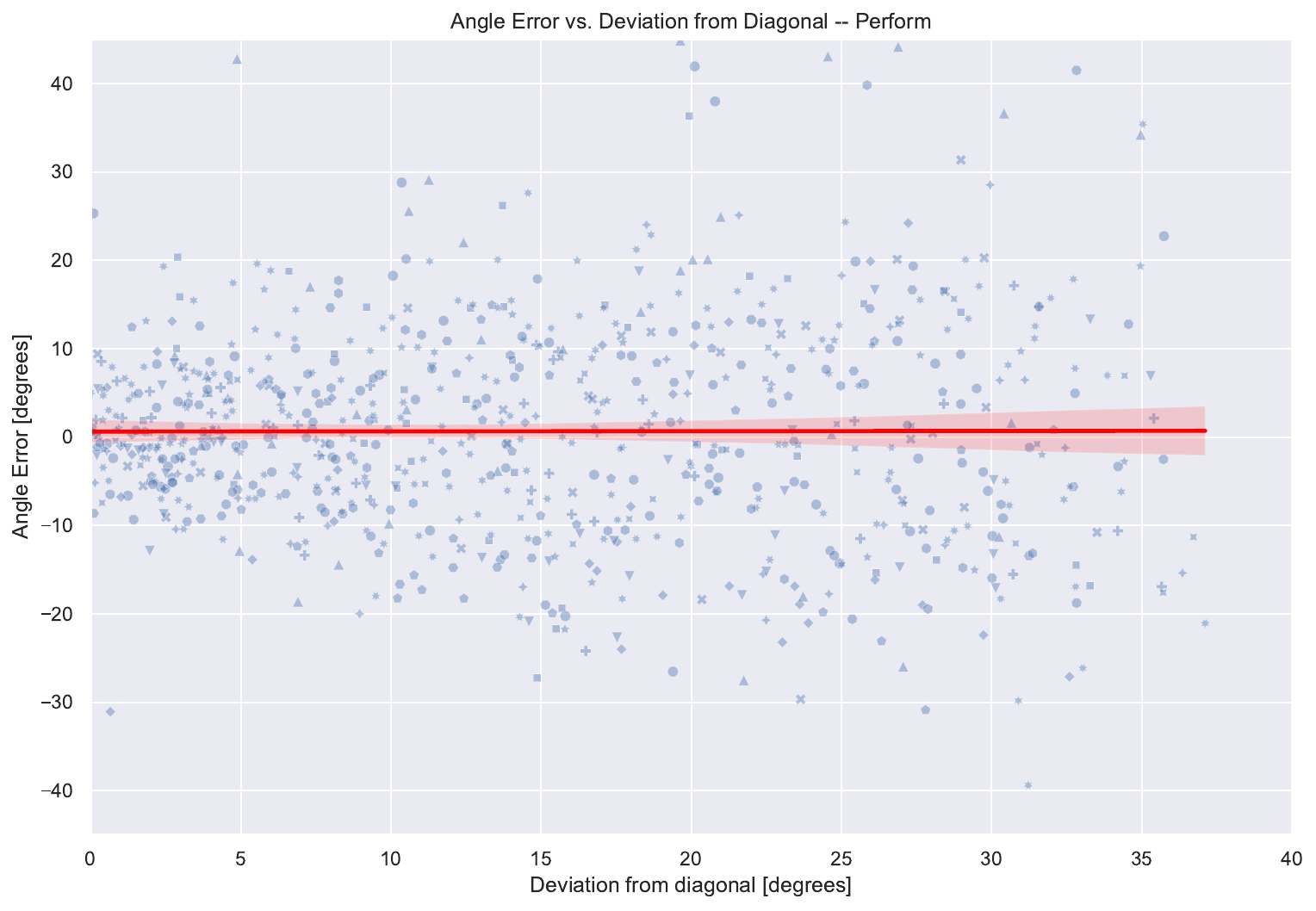}
  \caption  {Dependency of angle error (display limited to $\pm 45~\text{degrees}$) on deviation of stimulus direction from diagonal, in the Perform task. The population-level regression line is displayed in red, with $95\%$ confidence band of the entire line. Different participants are associated to different symbols. }
  \label{fig:angleErrorPerform_mixed}
\end{figure}

Fig.~\ref{fig:angleErrorPerform_mixed} shows how the angle error varies as a function of the stimulus direction angle in the Perform task. 
The results of a mixed linear model, with angular deviation as a fixed effect and participant as a random effect, are summarized in Table~\ref{tab:MLM_angle_perform}.

When the displayed movement occurs along a perfect diagonal angle, the angle is perceived and performed by tapping, on average, $0.695~\text{degrees}$ closer to the horizontal axis, but the difference is not significantly different from zero. The 95\% confidence interval of angle error for diagonal rhythms is $[-1.223, 2.612]$.
The slope of the regression line is $-0.002~\text{degrees/degree}$, not significantly different from zero. The 95\% confidence interval of slope is $ [-0.089, 0.084] $.
The standard deviation of the random intercepts across the 20 participants is $2.6~\text{degrees}$.

\begin{table*}[b]
    \centering
    \begin{tabular}{||p{4.6cm}|c|c|c|c c||} \hline
                    & Coef. & Std.Err. &  p & [0.025 & 0.975]\\ \hline \hline
 Intercept    &      0.695  &  0.978  & 0.478 & -1.223 & 2.612 \\ \hline
 Slope &  -0.002  &  0.044 & 0.963   & -0.089 & 0.084 \\ \hline
Variance of intercepts    &       6.737  &   0.283  & & & \\ \hline
    \end{tabular}
    \caption{Perform task: Statistical output of a mixed linear model with random intercepts, with angle error as dependent variable, angle deviation from diagonal as independent variable, and participant as random effect. }
    \label{tab:MLM_angle_perform}
\end{table*}


\section{Reaction time dependency of error}
In this section, we analyze how errors in speed and direction are related to the time it takes for a participant to respond.

\subsection{Speed error vs Reaction time}
\textbf{How does the time it takes to respond relate to the accuracy of judging speed? Is this relationship different between the Interpret and Perform tasks?}
\setlength{\parskip}{1em}

\begin{figure}[h]
  \centering
  \includegraphics[width=\columnwidth]{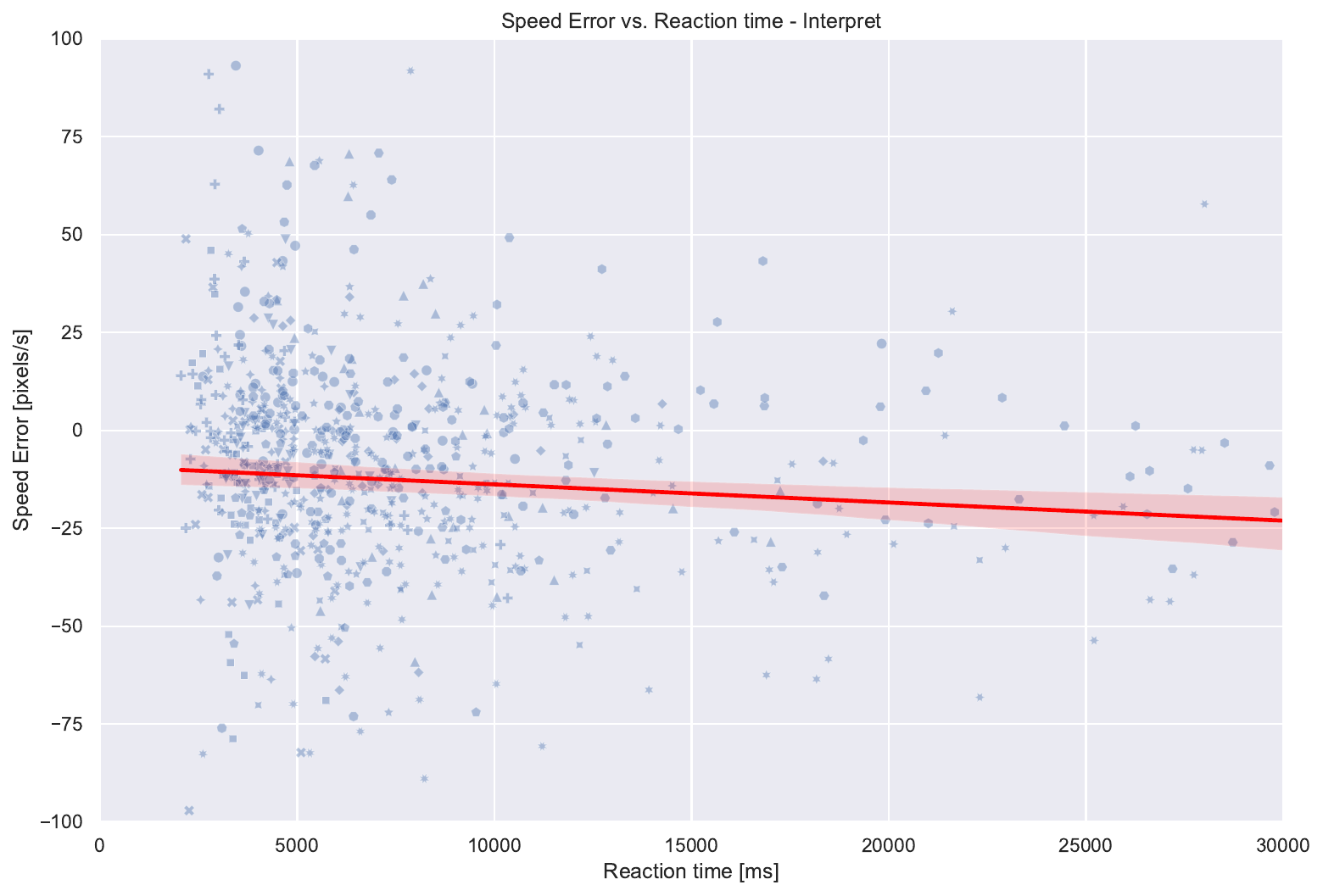}
  \caption{Dependency of speed error on reaction time in the Interpret task. The population-level regression line is displayed in red, with a 95\% confidence band.}
  \label{fig:speedErrorInterpret_onRT_mixed}
\end{figure}

Fig.~\ref{fig:speedErrorInterpret_onRT_mixed} displays the speed error as a function of reaction time for the Interpret task. The results of a mixed linear model, with reaction time as a fixed effect and participant as a random effect, are detailed in Table~\ref{tab:MLM_speed_onRT_interpret}. The model reveals a significant negative intercept of $-8.050~\text{pixels/s}$ ($p=0.034$), which indicates a baseline tendency for participants to produce a motion faster than the stimulus, independent of their reaction times. Furthermore, a small but significant negative slope of $-0.001$ ($p=0.026$) suggests that this overestimation of speed slightly increases as reaction time gets longer. The standard deviation of the random intercepts is $12.3~\text{pixels/s}$, indicating substantial individual differences in the baseline speed error.

\begin{table*}[t]
    \centering
    \begin{tabular}{||p{4.6cm}|c|c|c|c c||} \hline
                    & Coef. & Std.Err. &  p & [0.025 & 0.975]\\ \hline \hline
                    Intercept & -8.050 & 3.806 & 0.034 & -15.510 & -0.589 \\ \hline
                    Slope     & -0.001  & 0.000 & 0.026 & -0.001  & -0.000 \\ \hline
 Variance of intercepts & 151.778 & 1.663 & & & \\ \hline
    \end{tabular}
    \caption{Interpret task: Statistical output of a mixed linear model with random intercepts, with speed error as the dependent variable, reaction time as the independent variable, and participant as a random effect.}
    \label{tab:MLM_speed_onRT_interpret}
\end{table*}

\begin{figure}[h]
  \centering
  \includegraphics[width=\columnwidth]{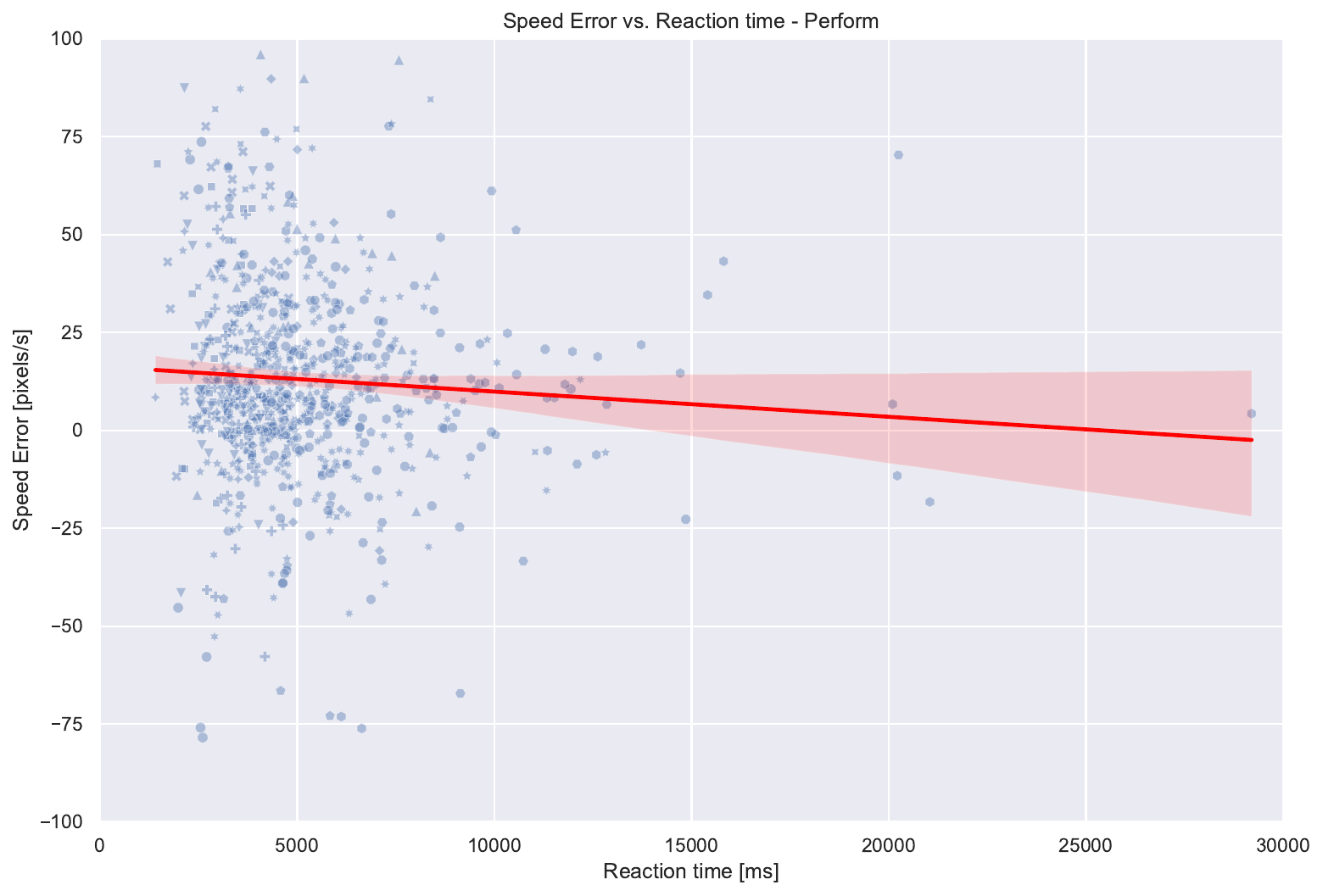}
  \caption{Dependency of speed error on reaction time in the Perform task. The population-level regression line is displayed in red, with a 95\% confidence band.}
  \label{fig:speedErrorPerform_onRT_mixed}
\end{figure}

For the Perform task, the relationship between speed error and reaction time is shown in Fig.~\ref{fig:speedErrorPerform_onRT_mixed} and Table~\ref{tab:MLM_speed_onRT_perform}. In this case, there is a significant positive intercept of $16.434~\text{pixels/s}$ ($p<0.001$), meaning participants initially tended to produce rhythms that were too slow for the target speed. However, the slope of the regression line is not significantly different from zero ($p=0.110$), indicating that the reaction time does not have a significant effect on the speed error in the Perform task. The standard deviation of the random intercepts is $6.75~\text{pixels/s}$, showing a more modest variability among participants compared to the Interpret task.

\begin{table*}[t]
    \centering
    \begin{tabular}{||p{4.6cm}|c|c|c|c c||} \hline
                    & Coef. & Std.Err. & p & [0.025 & 0.975]\\ \hline \hline
 Intercept          & 16.434  & 2.770 & 0.000 & 11.006 & 21.862 \\ \hline
 Slope     & -0.001  & 0.000 & 0.110 & -0.001 & 0.000 \\ \hline
 Variance of intercepts & 45.563 & 0.801 & & & \\ \hline
    \end{tabular}
    \caption{Perform task: Statistical output of a mixed linear model with random intercepts, with speed error as the dependent variable, reaction time as the independent variable, and participant as a random effect.}
    \label{tab:MLM_speed_onRT_perform}
\end{table*}


\subsection{Angle error vs Reaction time}
\textbf{Does taking longer to respond affect the accuracy of judging the direction of movement? Does this differ between the Interpret and Perform tasks?}
\setlength{\parskip}{1em}

\begin{figure}[h]
  \centering
  \includegraphics[width=\columnwidth]{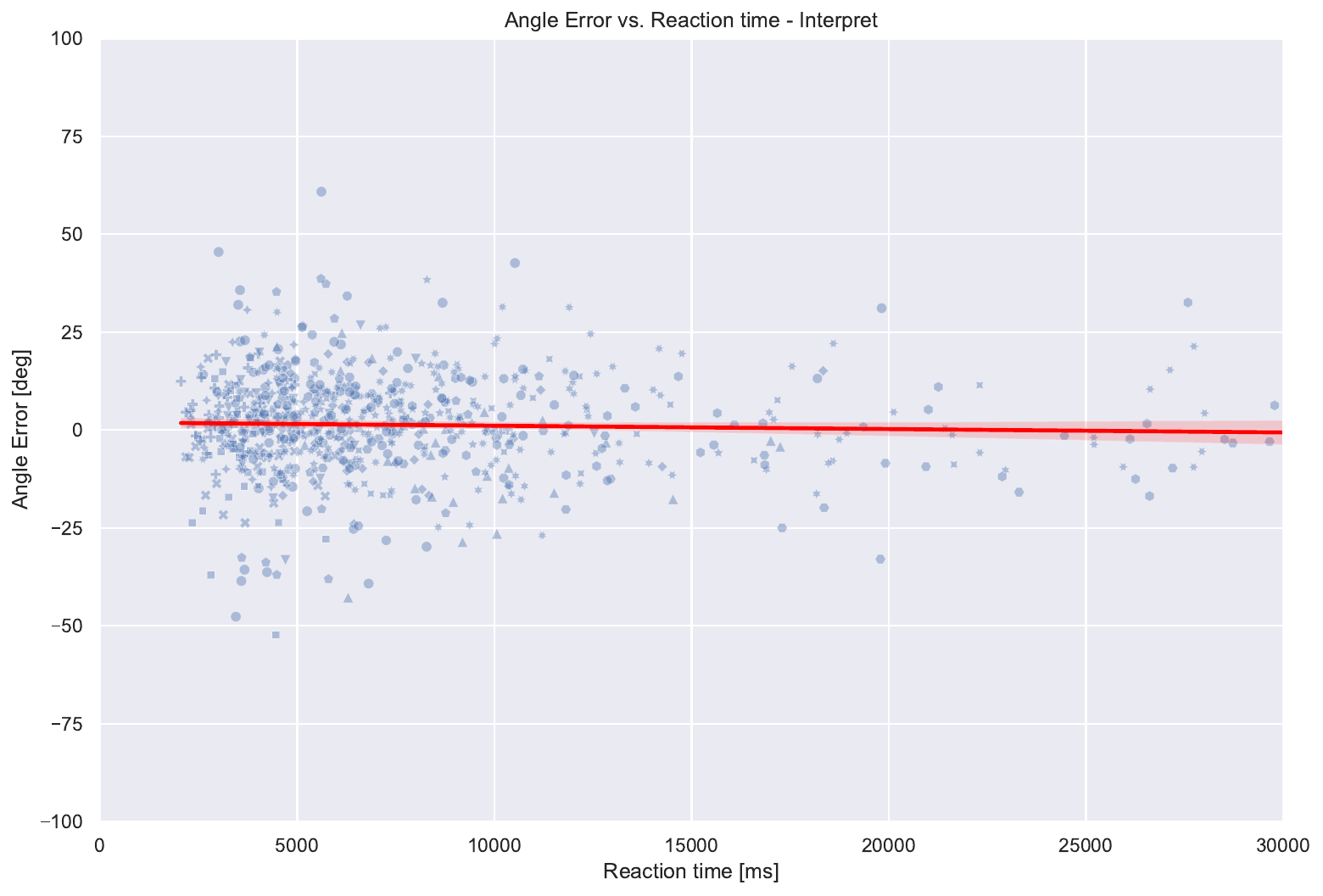}
  \caption{Dependency of angle error on reaction time in the Interpret task. The population-level regression line is displayed in red, with a 95\% confidence band.}
  \label{fig:angleErrorInterpret_onRT_mixed}
\end{figure}

In contrast to speed error, the angle error shows no significant dependency on reaction time in either task. For the Interpret task (Fig.~\ref{fig:angleErrorInterpret_onRT_mixed} and Table~\ref{tab:MLM_angle_onRT_interpret}), both the intercept and the slope of the regression line are not significantly different from zero ($p=0.082$ and $p=0.346$, respectively). This suggests that participants' accuracy in judging direction is not biased at the start and does not change with longer reaction times. The standard deviation of the random intercepts across the 20 participants is $3.2~\text{degrees}$, showing a small variability among participants in their angle offset.

\begin{table*}[b]
    \centering
    \begin{tabular}{||p{4.6cm}|c|c|c|c c||} \hline
                    & Coef. & Std.Err. & p & [0.025 & 0.975]\\ \hline \hline
 Intercept          & 1.941   & 1.115 & 0.082 & -0.243 & 4.126 \\ \hline
 Slope     & 0.000   & 0.000 & 0.346 & -0.000 & 0.000 \\ \hline
 Variance of intercepts & 10.242 & 0.377 & & & \\ \hline
    \end{tabular}
    \caption{Interpret task: Statistical output of a mixed linear model with random intercepts, with angle error as the dependent variable, reaction time as the independent variable, and participant as a random effect.}
    \label{tab:MLM_angle_onRT_interpret}
\end{table*}

\begin{figure}[h]
  \centering
  \includegraphics[width=\columnwidth]{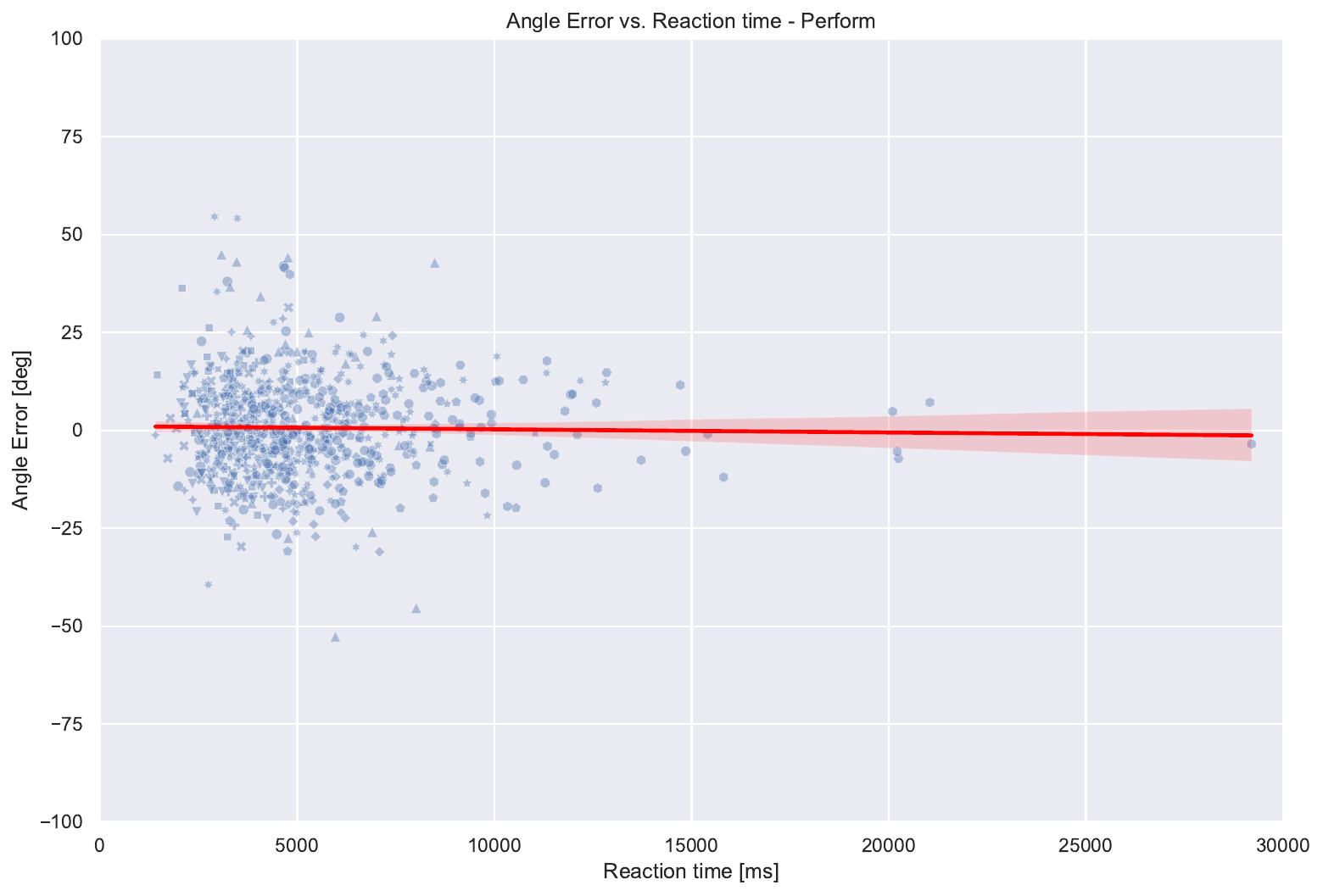}
  \caption{Dependency of angle error on reaction time in the Perform task. The population-level regression line is displayed in red, with a 95\% confidence band.}
  \label{fig:angleErrorPerform_onRT_mixed}
\end{figure}

Similarly, for the Perform task (Fig.~\ref{fig:angleErrorPerform_onRT_mixed} and Table~\ref{tab:MLM_angle_onRT_perform}), the analysis reveals no significant effects. The intercept and slope are both not significantly different from zero ($p=0.369$ and $p=0.651$, respectively), and the standard deviation of the random intercepts among participants is $2.6~\text{degrees}$. These results indicate that, for both interpreting rhythms into motion and performing rhythms from motion, the accuracy of the directional component of the response is independent of how long it takes  for the participant to initiate that response.

\begin{table*}[b]
    \centering
    \begin{tabular}{||p{4.6cm}|c|c|c|c c||} \hline
                    & Coef. & Std.Err. & p & [0.025 & 0.975]\\ \hline \hline
 Intercept          & 1.123  & 1.251  & 0.369 & -1.328 & 3.575 \\ \hline
 Slope     & 0.000   & 0.000  & 0.651 & -0.000 & 0.000 \\ \hline
 Variance of intercepts & 6.831 & 0.286 & & & \\ \hline
    \end{tabular}
    \caption{Perform task: Statistical output of a mixed linear model with random intercepts, with angle error as the dependent variable, reaction time as the independent variable, and participant as a random effect.}
    \label{tab:MLM_angle_onRT_perform}
\end{table*}


\section{Speed dependency of reaction time}
In this section, we examine how the reaction time of participants varies as a function of the stimulus speed.

\textbf{Does the speed of the stimulus affect how quickly participants respond? Is this effect present in both the Interpret and Perform tasks?}
\setlength{\parskip}{1em}

\begin{figure}[h]
  \centering
  \includegraphics[width=\columnwidth]{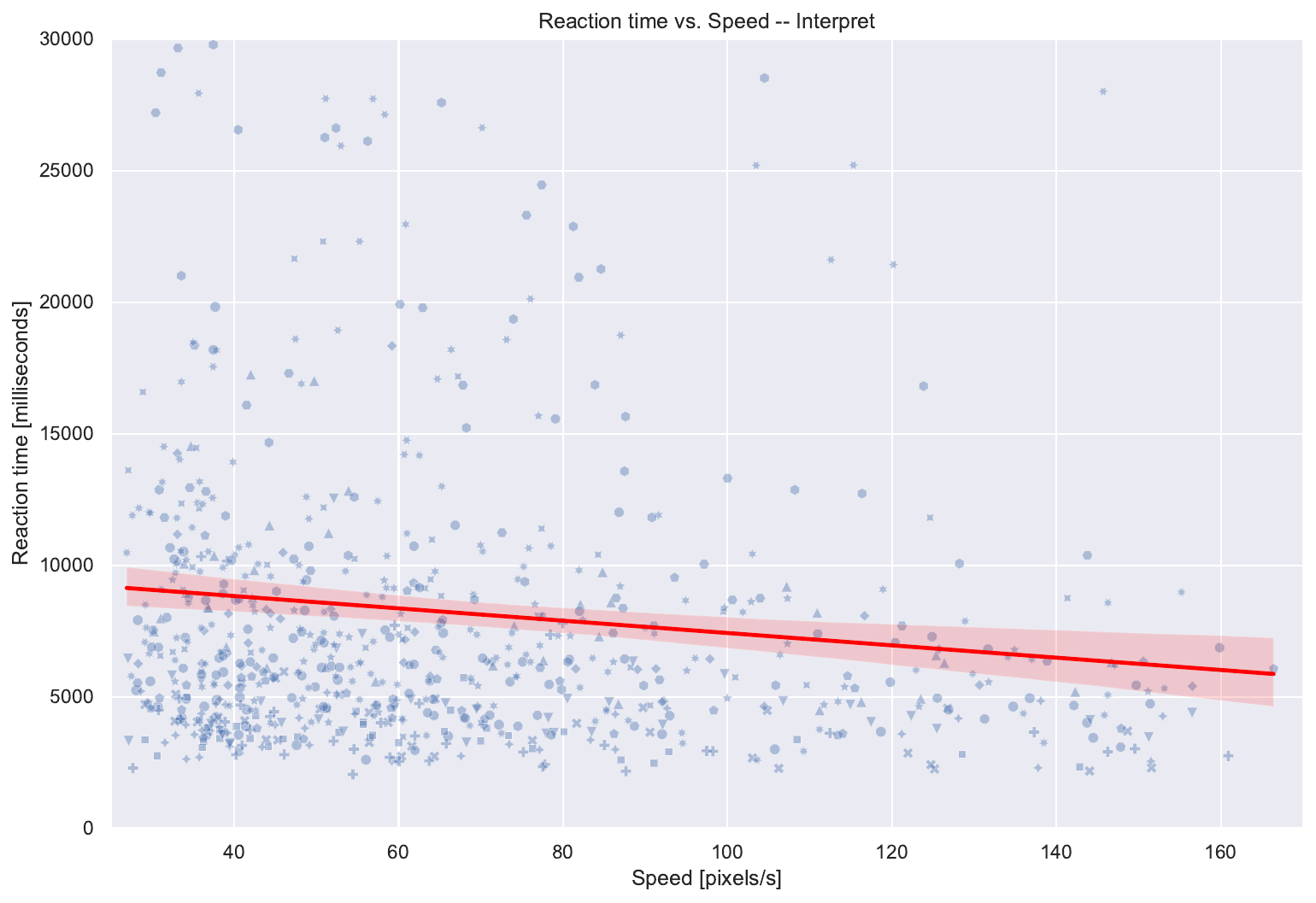}
  \caption{Dependency of reaction time on stimulus speed in the Interpret task. The population-level regression line is displayed in red, with a 95\% confidence band.}
  \label{fig:reactionTimeInterpret_onSpeed_mixed}
\end{figure}

For the Interpret task, we analyze the relationship between the speed encoded in the auditory rhythm and the participant's reaction time, as shown in Figure~\ref{fig:reactionTimeInterpret_onSpeed_mixed}. The results of a mixed linear model are summarized in Table~\ref{tab:MLM_RT_onSpeed_interpret}. The model reveals a significant intercept of $9901~\text{ms}$ ($p < 0.001$) and a significant negative slope of $-25.70~\text{ms/(pixels/s)}$ ($p < 0.001$). This indicates that participants react more quickly to faster-paced rhythms. The standard deviation of the random intercepts across participants is substantial, at $4763~\text{ms}$, highlighting large individual differences in overall reaction speed.

\begin{table*}[t]
    \centering
    \begin{tabular}{||p{4.6cm}|c|c|c|c c||} \hline
                    & Coef. & Std.Err. &  p & [0.025 & 0.975]\\ \hline \hline
 Intercept          & 9901.027  & 1129.426 & 0.000 & 7687.393 & 12114.661 \\ \hline
 Slope     & -25.698  & 5.060 & 0.000 & -35.616  & -15.781 \\ \hline
 Variance of intercepts & 22692267.581 & 1700.399 & & & \\ \hline
    \end{tabular}
    \caption{Interpret task: Statistical output of a mixed linear model with random intercepts, with reaction time as the dependent variable, stimulus speed as the independent variable, and participant as a random effect.}
    \label{tab:MLM_RT_onSpeed_interpret}
\end{table*}

\begin{figure}[h]
  \centering
  \includegraphics[width=\columnwidth]{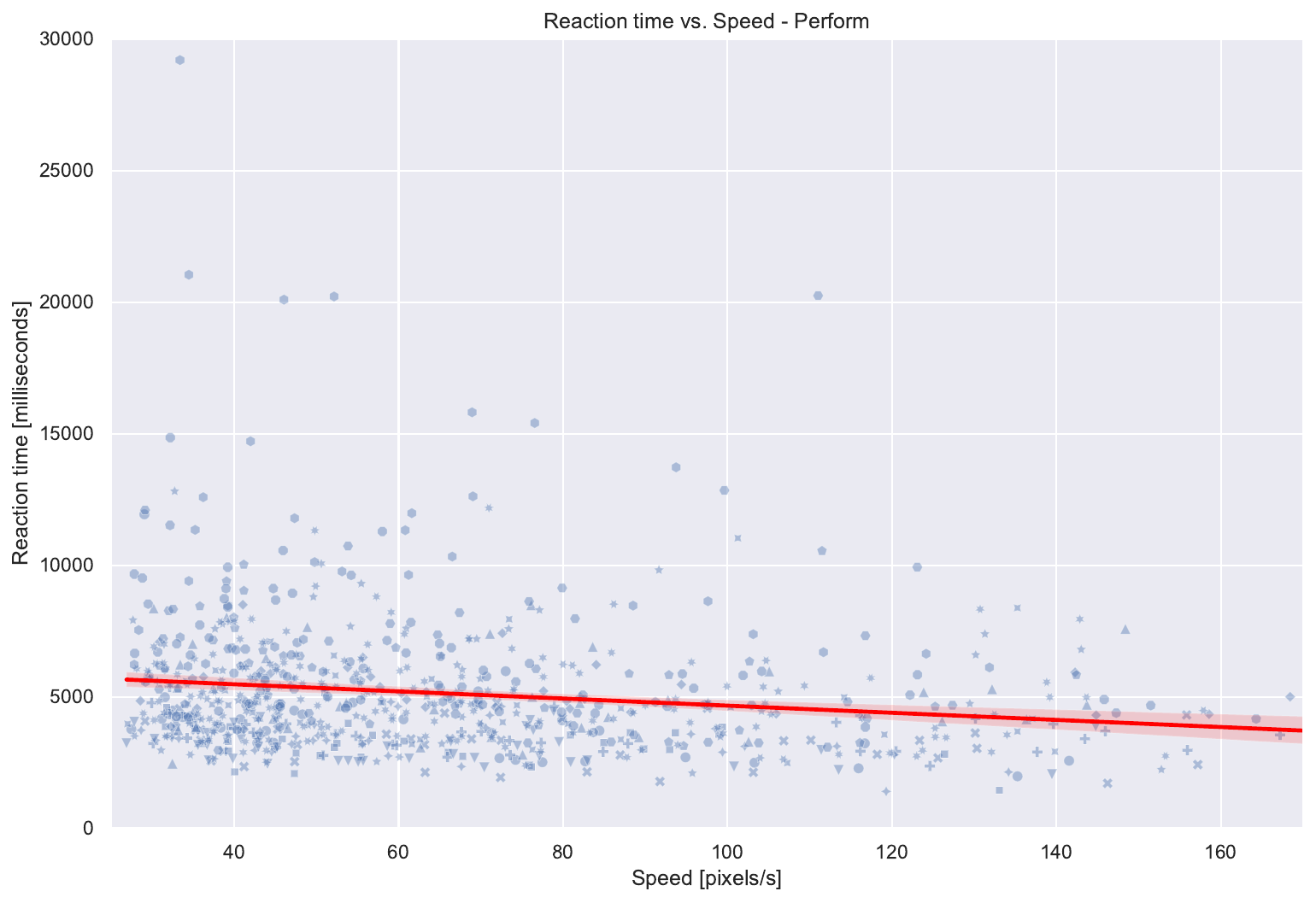}
  \caption{Dependency of reaction time on stimulus speed in the Perform task. The population-level regression line is displayed in red, with a 95\% confidence band.}
  \label{fig:reactionTimePerform_onSpeed_mixed}
\end{figure}

A similar trend is observed in the Perform task, where participants respond to a moving visual stimulus (Figure~\ref{fig:reactionTimePerform_onSpeed_mixed}). The mixed linear model (Table~\ref{tab:MLM_RT_onSpeed_perform}) shows a significant intercept of $5879~\text{ms}$ ($p < 0.001$) and a significant negative slope of $-11.46~\text{ms/(pixels/s)}$ ($p < 0.001$). This confirms that faster visual movements also lead to quicker responses. The standard deviation of random intercepts among participants is approximately $1567~\text{ms}$, again indicating notable variability between individuals, though less pronounced than in the Interpret task.

\begin{table*}[t]
    \centering
    \begin{tabular}{||p{4.6cm}|c|c|c|c c||} \hline
                    & Coef. & Std.Err. & p & [0.025 & 0.975]\\ \hline \hline
 Intercept          & 5879.482  & 386.907 & 0.000 & 5121.159 & 6637.806 \\ \hline
 Slope     & -11.462  & 2.225 & 0.000 & -15.823  & -7.102 \\ \hline
 Variance of intercepts & 2458126.179 & 422.068 & & & \\ \hline
    \end{tabular}
    \caption{Perform task: Statistical output of a mixed linear model with random intercepts, with reaction time as the dependent variable, stimulus speed as the independent variable, and participant as a random effect.}
    \label{tab:MLM_RT_onSpeed_perform}
\end{table*}


\section{Angle from diagonal dependency of reaction time}
Here, we investigate whether the direction of the stimulus, specifically its deviation from a 45-degree diagonal, influences reaction time.

\textbf{Is it faster to respond to diagonal movements compared to movements closer to the main axes? How does this differ between the Interpret and Perform tasks?}
\setlength{\parskip}{1em}

\begin{figure}[h]
  \centering
  \includegraphics[width=\columnwidth]{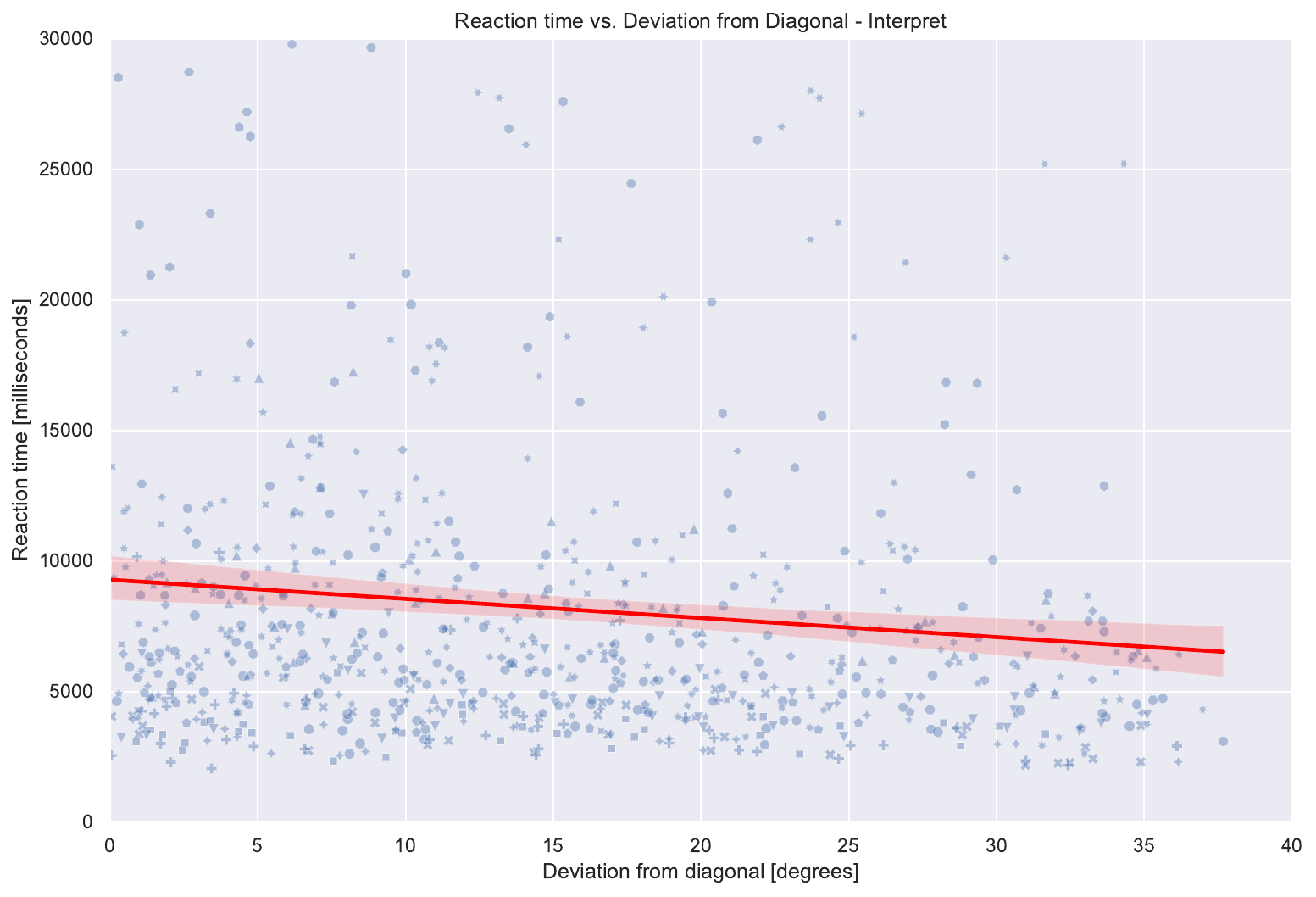}
  \caption{Dependency of reaction time on stimulus angle's deviation from diagonal in the Interpret task. The population-level regression line is displayed in red, with a 95\% confidence band.}
  \label{fig:reactionTimeDeviationInterpret_mixed}
\end{figure}

For the Interpret task, the analysis (Figure~\ref{fig:reactionTimeDeviationInterpret_mixed} and Table~\ref{tab:MLM_RT_onDeviation_interpret}) shows that the reaction time for a perfectly diagonal stimulus (zero deviation) is approximately $9346~\text{ms}$ ($p < 0.001$). The slope is significant and negative ($-79.00~\text{ms/degree}$, $p < 0.001$), indicating that participants  react faster as the stimulus direction moves further away from the diagonal and closer to the main axes. The standard deviation of the random intercepts is very large, at approximately $4758~\text{ms}$.

\begin{table*}[b]
    \centering
    \begin{tabular}{||p{4.6cm}|c|c|c|c c||} \hline
                    & Coef. & Std.Err. & p & [0.025 & 0.975]\\ \hline \hline
 Intercept          & 9346.417  & 1104.285 & 0.000 & 7182.059 & 11510.775 \\ \hline
 Slope     & -78.997  & 16.724 & 0.000 & -111.776  & -46.219 \\ \hline
 Variance of intercepts & 22642625.283 & 1693.028 & & & \\ \hline
    \end{tabular}
    \caption{Interpret task: Statistical output of a mixed linear model with random intercepts, with reaction time as the dependent variable, deviation from diagonal as the independent variable, and participant as a random effect.}
    \label{tab:MLM_RT_onDeviation_interpret}
\end{table*}

\begin{figure}[h]
  \centering
  \includegraphics[width=\columnwidth]{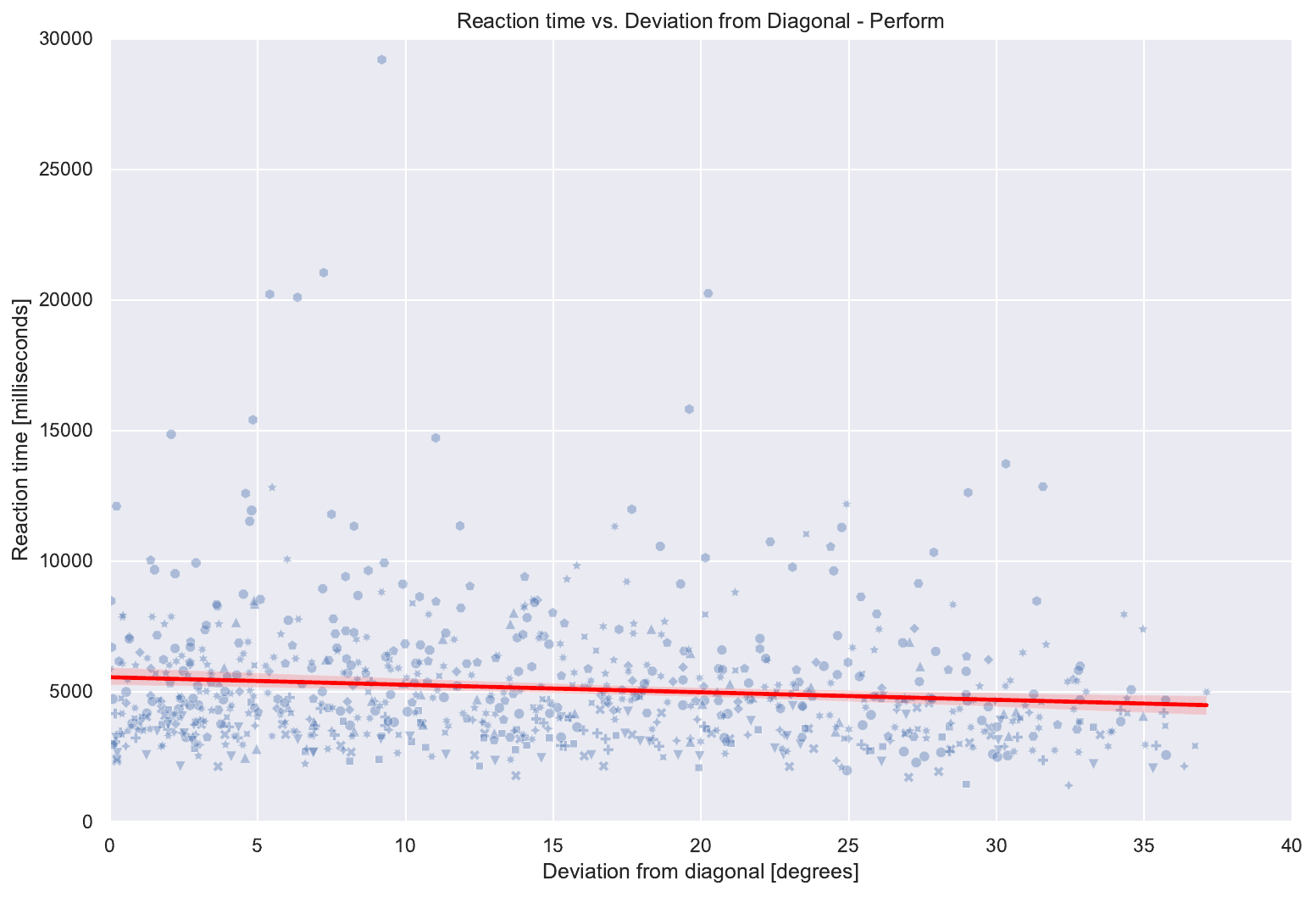}
  \caption{Dependency of reaction time on stimulus angle's deviation from diagonal in the Perform task. The population-level regression line is displayed in red, with a 95\% confidence band.}
  \label{fig:reactionTimeDeviation_Perform_mixed}
\end{figure}

The Perform task shows a similar pattern (Figure~\ref{fig:reactionTimeDeviation_Perform_mixed}). The intercept, representing the reaction time for a diagonal stimulus, is $5439~\text{ms}$ ($p < 0.001$). The slope is also significantly negative ($-21.58~\text{ms/degree}$, $p = 0.003$), as shown in Table~\ref{tab:MLM_RT_onDeviation_perform}. This confirms that, for the Perform task as well, reaction times tend to be shorter for movements directed closer to the horizontal or vertical axes compared to diagonal ones. The standard deviation of random intercepts is approximately $1574~\text{ms}$.

\begin{table*}[b]
    \centering
    \begin{tabular}{||p{4.6cm}|c|c|c|c c||} \hline
                    & Coef. & Std.Err. & p & [0.025 & 0.975]\\ \hline \hline
 Intercept          & 5439.161  & 375.013 & 0.000 & 4704.149 & 6174.172 \\ \hline
 Slope     & -21.579  & 7.232 & 0.003 & -35.753  & -7.405 \\ \hline
 Variance of intercepts & 2480191.440 & 421.511 & & & \\ \hline
    \end{tabular}
    \caption{Perform task: Statistical output of a mixed linear model with random intercepts, with reaction time as the dependent variable, deviation from diagonal as the independent variable, and participant as a random effect.}
    \label{tab:MLM_RT_onDeviation_perform}
\end{table*}


\section{NASA-TLX Questionnaires}
Participants were asked to rate their mental demand, physical demand, temporal demand, performance, effort and frustration on ordinal scales. We considered each individual scale and refrained from extracting a summary load index.  Non-parametric testing is appropriate to compare the ratings between conditions~\cite{Norman2010LikertStatistics}.

Table~\ref{table:questionnaire} reports the median and inter-quartile range of the responses to the six questions of the Raw-NASA-TLX questionnaire. A Wilcoxon signed-rank test does not reveal any significant difference between the responses for the two tasks. In general, participants found the tasks quite mentally demanding, and quite physically undemanding. They were moderately satisfied of their performance (negative values correspond to better performance), although they had to put significant effort. Frustration is low.

\begin{table*}[t]
\begin{center}
\begin{tabular}{||l|r|r|l||} 
 \hline
 Question & {Interpret} & {Perform} & p-value \\ 
 \hline\hline
mental demand & 5.5(4.25) & 4.5(5.25) & n.s. \\
physical demand & -6.5(6.25) & -6.0(5.75) & n.s. \\
temporal demand & -1.0(6.5) & -2.5(8.0) & n.s. \\
performance & -1.0(9.0) & -2.5(9.0) & n.s. \\
effort & 6.0(4.5) & 4.5(4.0) & n.s. \\
frustration & -5.0(9.25) & -6.0(8.5) & n.s. \\
 \hline
\end{tabular}
\end{center}
\caption{Median (IQR) of the ratings for each of the six questions of the Raw-NASA-TLX questionnaire.}
\label{table:questionnaire}
\end{table*}
